\documentclass[sigconf]{acmart}
\usepackage{acmart-taps}

\copyrightyear{2027}
\acmYear{2027}
\setcopyright{cc}
\setcctype{by}
\acmConference[CHI '27]{Proceedings of the 2027 CHI Conference on Human Factors in Computing Systems}{May 10--14, 2027}{Pittsburgh, PA, USA}
\acmBooktitle{Proceedings of the 2027 CHI Conference on Human Factors in Computing Systems (CHI '27), May 10--14, 2027, Pittsburgh, PA, USA}
\acmDOI{10.1145/3856830.3876795}
\acmISBN{979-8-4007-3071-9/2027/05}

\usepackage{makecell}
\begin{document}
\title{``It's MY writing'': Making Sense of the Claude Watermark Controversy}

\author{Huiqian Lai}
\affiliation{%
\department{School of Information Studies}
  \institution{Syracuse University}
  \city{Syracuse}
  \state{New York}
  \country{USA}}
\email{hlai12@syr.edu}

\author{Runze Ding}
\authornote{Corresponding author.}
\affiliation{%
\department{School of Culture and Communication}
  \institution{Swansea University}
  \city{Swansea}
  \country{United Kingdom}}
\email{runze.ding@swansea.ac.uk}

\begin{abstract}
In August 2026, Anthropic proposed an invisible text watermark for Claude, prompting debate over how detection results should inform judgments about writers. We clustered 21,313 X posts to identify key topics and guide purposive sampling. Qualitative analysis of 1,537 posts identified four interpretive practices.
A positive result could not show whether Claude drafted or heavily edited a text. Accounts of drafting and editing did not settle authorship because participants disagreed over what counted as writing. Some supporters treated accepting the watermark as a sign of honesty, so writers who disclosed AI use still risked suspicion for objecting. Participants asked whether writers could verify results themselves and who should judge their work. We argue that writers' agency includes examining the evidence, explaining their contributions, and having objections considered by someone authorized to revise the judgment. We recommend that institutions share detection reports with writers and that AI providers explain detection limits.
\end{abstract}

\ccsdesc[500]{Human-centered computing~Empirical studies in HCI}

\keywords{AI watermarking, AI-assisted writing, Authorship, AI disclosure, Sensemaking, Claude}
\begin{teaserfigure}
  \centering
  \includegraphics[width=\textwidth]{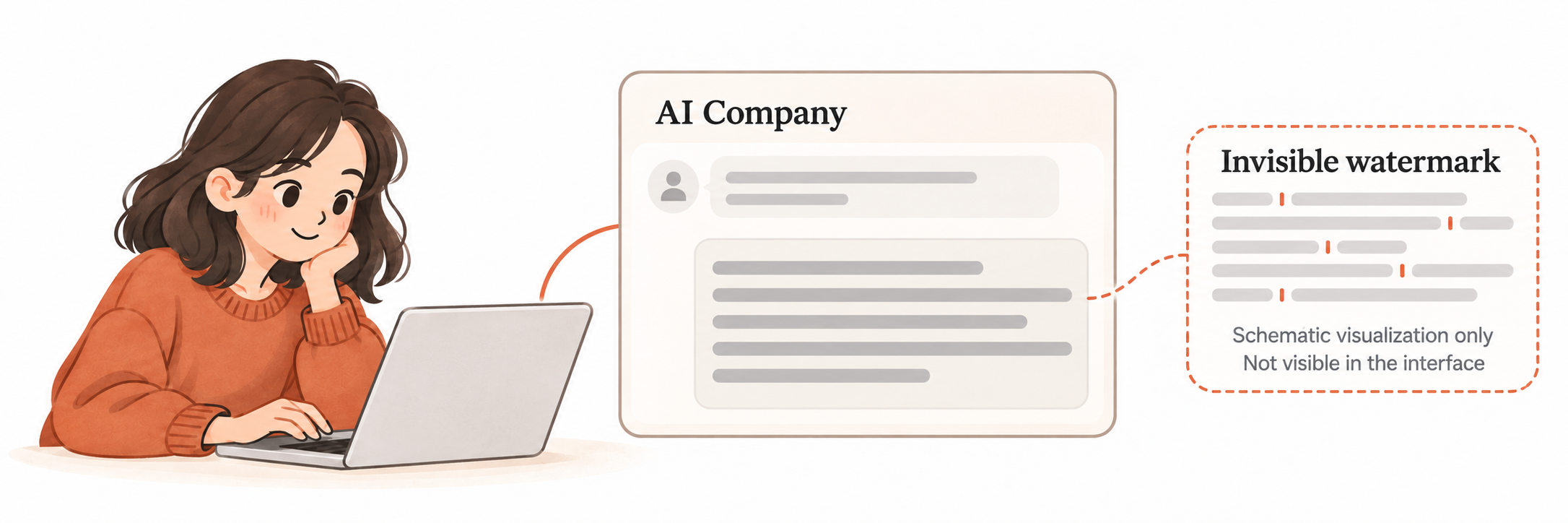}
  \caption{Conceptual illustration of invisible text watermarking in AI-assisted writing. Illustration generated with GPT-6 Astra (OpenAI).}
  \Description{A person uses a laptop connected to a generic chat window titled AI Company. The chat displays ordinary text with no visible watermark. A dashed line connects the response to a separate inset titled Invisible watermark, where orange marks among gray text lines represent the hidden watermark schematically. The inset states that these marks are not visible in the interface.}
  \label{fig:teaser}
\end{teaserfigure}

\maketitle

\section{Introduction}
\label{sec:introduction}

On August 11, 2026, news of Anthropic's planned text watermarking prompted backlash on X~\cite{wm_techcrunch2026_announce,wm_forbes2026_backlash}. The company presented the policy as part of its response to the EU AI Act, with invisible watermarks intended to make outputs from new Claude models machine-detectable~\cite{wm_anthropic2026_support}.
Users worried that using Claude to proofread their own drafts could leave their writing classified as AI-generated, while programmers questioned whether watermarking would affect code quality~\cite{wm_forbes2026_backlash}.
Some subscribers reported canceling paid plans, critics likened the watermark to a ``scarlet letter''~\cite[para.~3]{wm_inc2026_cancel}, and developers circulated proposed removal tools~\cite{wm_wired2026_workarounds}.
Anthropic's August 14 explanation stated that a positive detection result indicates likely Claude involvement but leaves open whether Claude drafted the text or heavily edited a human draft~\cite{wm_anthropic2026_watermark}. The dispute centered on how evidence of AI involvement should inform judgments about a person's writing, honesty, and contribution.

AI-assisted writing includes forms of contribution that an indication of AI use alone cannot distinguish. Assistance can modify, augment, or generate a person's message~\cite{wm_hancock2020}. Judgments about credit vary with the type and amount of AI contribution and, for some contributions, who initiated the work~\cite{wm_he2025_credit}. How that involvement is represented also matters. People who use AI can receive less favorable assessments of competence and motivation~\cite{wm_reif2025_social_penalty}.
An ``AI-generated'' label lowered perceived accuracy even for true or human-written headlines, and readers tended to interpret an undefined label as indicating full automation~\cite{wm_altay2024_labels}.
Provenance and disclosure research addresses these distinctions by helping writers document contributions, examining preferences for different labels, and testing more specific descriptions of assistance~\cite{wm_hoque2024_hallmark,wm_jung2025_generated_modified,wm_altay2024_labels}. Detecting AI involvement does not by itself establish what the writer contributed.

People therefore have to work out what it means for a writer when their text carries the watermark.
Research on algorithmic sensemaking explains how people construct accounts of opaque systems from experience, experimentation, and others' explanations~\cite{wm_devito2018_formation}. Studies of algorithmic backlash and dark-pattern controversies further show how people publicly challenge interpretations and argue for different responses~\cite{wm_devito2017_riptwitter,wm_sharma2026_darkpatterns}.
In those studies, the disputes concerned how platforms treated their users. By contrast, a text watermark can become evidence used to judge the user's own writing. Less is known about how people negotiate judgments about writers based on evidence of AI involvement. Such judgments involve what detection establishes about the writer's contribution, what writers should disclose, and who may use the result to make decisions about their work.

We ask: \textit{\textbf{How did participants in public discussion negotiate the meaning and implications of Claude's proposed text watermark?}}
We address this overarching question through three research questions specified in Section~\ref{sec:rw-social-meaning}. Our exploratory study combines computational and qualitative analysis of English-language posts from X. The study covers August 10--19, 2026 (UTC), spanning the announcement and the early public discussion~\cite{wm_forbes2026_backlash,wm_wired2026_workarounds}. Following controversy analysis~\cite{wm_marres2015_issues}, we examine how participants state, challenge, and revise the reasons they give for their judgments in public discussion. We use computational clustering to map the issues raised across the 21,313 relevant posts.
We then examine arguments and reply exchanges in a final analytic corpus of 1,537 posts, retained from a purposive sample, through contextual reading, structured coding, and cross-case comparison.

We identify four interpretive practices, and our analysis of them yields three key insights:
(1) A positive detection result indicated likely AI involvement but could not establish authorship. The result left open what Claude did (\hyperref[sec:findings-bounding-the-trace]{\textit{Bounding the Trace}}), and participants used details about who drafted and who edited the text to argue about what counted as writing and who should get credit (\hyperref[sec:findings-reconstructing-contribution]{\textit{Reconstructing Contribution}});
(2) A writer could disclose AI use and still face suspicion. Some supporters took accepting the watermark as a sign of honesty and read objections to it as concealment, an inference that could apply even to a writer who explained how they used Claude (\hyperref[sec:findings-moralizing-the-trace]{\textit{Moralizing the Trace}});
(3) Writers could be judged on a positive result without being able to verify whether their text carried the watermark. Participants asked who would have access to the detector and who should decide how to use the result (\hyperref[sec:findings-adjudicating-the-trace]{\textit{Adjudicating the Trace}}).
Participants used similar readings of the watermark to justify different responses and gave different reasons for the same response.

This paper makes four contributions to the HCI community:
(1) We identify four interpretive practices through which participants linked watermark detection to disputes over authorship, honesty, and who could verify or act on a result. To our knowledge, this is the first empirical HCI study of the Claude watermark controversy;
(2) We extend research on authorship attribution~\cite{wm_formosa2025_authorship,wm_he2025_credit} by showing how participants used accounts of writing and editing to contest the application of authorship standards. We add to research on AI disclosure and labeling~\cite{wm_jung2025_generated_modified} by showing that some supporters treated willingness to accept the provider's watermark as a sign of honesty. Under this expectation, an objection could invite suspicion of concealment even when a writer explained their AI use;
(3) Building on research on agency and contestability~\cite{wm_bennett2023_agency,wm_alfrink2023_contestable}, we extend the discussion of writers' agency from control over composition to participation in evaluation. We argue that writers should be able to examine the evidence, standards, and reasoning behind a judgment, explain their contributions, and challenge how the evidence was interpreted. Their agency also depends on whether a reviewer considers their reasons for objecting;
(4) We offer recommendations for institutions that use watermark evidence to evaluate writing, and for AI providers that issue detection reports, on how to support writers who question an authorship judgment.

AI transparency rules such as Article~50(2) of the EU AI Act require providers to mark certain AI-generated or manipulated text outputs in a machine-readable format~\cite{wm_eu2024_ai_act}. Our analysis of the controversy over Claude's proposed watermark offers an early view of the disputes that may arise when institutions use detection results to evaluate writers and their work.
\section{Related Work}
\subsection{Human--AI Writing: Contested Attribution and Evaluation}

AI involvement spans writing practices that differ in who develops ideas, supplies language, and revises the text. 
AI-mediated communication is communication between people in which a computational agent modifies, augments, or generates messages on a person's behalf to help pursue communicative goals~\cite{wm_hancock2020}.
LLM writing tools support these contributions across idea development, drafting, and revision~\cite{wm_lee2024_design_space,wm_reza2025_cowriting}, with writers moving repeatedly between composing, requesting output, and selecting or revising generated material~\cite{wm_lee2022_coauthor,wm_luther2024_teaming}. Research on supportive-message composition distinguishes adopting generated text, refining it through prompts or edits, and seeking guidance before writing in one's own words~\cite{wm_meng2025_support}. An indication of AI involvement can therefore refer to different distributions of writing work.
Readers in a co-writing study had difficulty identifying which parts of a finished text the writer had composed with AI assistance~\cite{wm_hwang2025_authenticity}.
Readers also struggled to distinguish human-written from AI-generated self-presentations~\cite{wm_jakesch2023_heuristics}.

Writers' judgments about authorship and their sense of ownership both depend on contribution and control, but the two can diverge. Writers' sense of ownership reflects the control they retain over contributions they value, including ideas, language, and revision~\cite{wm_reza2025_cowriting,wm_carrera2026_agency,wm_polimetla2026_ownership,wm_kadoma2024_inclusion}. Experiments in email, story, and essay writing find stronger ownership when writers draft the text themselves and use AI for refinement than when AI supplies the draft~\cite{wm_sharma2025_whodunit,wm_gero2026_stages}. Agency and authorship also involve selecting, rejecting, and reworking suggestions toward writers' goals~\cite{wm_rafner2025_agency,wm_sabbaghan2025_scholarship}. The type and extent of assistance also shape how others assign authorship credit. Credit judgments distinguish idea generation from spelling and grammar correction~\cite{wm_he2025_credit}. When a novelist received more assistance, participants agreed less strongly that the novelist should be listed as an author~\cite{wm_formosa2025_authorship}. Yet writers may declare themselves authors while feeling little ownership of generated text, a pattern termed the \textit{AI Ghostwriter Effect}~\cite{wm_draxler2024_ghostwriter}. With HaLLMark's provenance visualizations, writers could better identify their contributions and reported greater control over the process~\cite{wm_hoque2024_hallmark}. Felt ownership, declared authorship, and external judgments of contribution are therefore related but distinct, and the finished text settles none of them.

Readers judge both whether AI assistance should be disclosed and what that assistance implies about the work and its writer. In a vignette study, readers considered disclosure more necessary when writers incorporated AI output into their text with little or no revision~\cite{wm_fang2026_disclosure_necessity}.
In online self-presentation, the \textit{Replicant Effect} describes reduced trust in Airbnb hosts whose profiles are labeled or suspected to be AI-written when readers encounter a mixture of purportedly human- and AI-written profiles~\cite{wm_jakesch2019_replicant}. AI attribution can also lower perceived credibility in news and science communication~\cite{wm_liu2023_labeling,wm_lermann2024_authorship}. Headline experiments find penalties even for true or human-written material labeled AI-generated~\cite{wm_longoni2022_news,wm_altay2024_labels}. In Altay and Gilardi's study, the most endorsed interpretation of an AI-generated label is that ``AI wrote the whole article''~\cite[p.~8]{wm_altay2024_labels}. Explaining that AI improved style or supplied a draft weakens the penalty. Effects also vary by task. Disclosing generation lowers quality ratings for essays and stories, whereas disclosing editing lowers ratings for stories but not essays~\cite{wm_li2024_disclosure}. Descriptions of AI-influenced, AI-assisted, and AI-generated news yield different credibility judgments~\cite{wm_merle2026_disclosure}, and explicit human control mitigates penalties in corporate communication even when the human supplies less text~\cite{wm_haupt2025_control}. Silence and disclosure have different effects. In realistic communication scenarios, unspecified authorship produces impressions comparable to declared human authorship, while AI disclosure produces more negative impressions~\cite{wm_zhu2026_ignorance}.

Institutional consequences depend on the conduct at issue and the rules applied to it. University and journal policies connect unacknowledged AI use to integrity concerns~\cite{wm_avery2024_attribution}. In \textit{Mata v.\ Avianca}, sanctions concerned the submission of fabricated AI-generated legal authorities~\cite{wm_avery2024_attribution,wm_mata2023_sanctions}. Attribution errors pose a separate risk. An evaluation of seven output-based detectors found frequent misclassification of non-native English essays as AI-generated, exposing legitimate work to potentially unfair educational evaluation~\cite{wm_liang2023_detectors}.
On Reddit, students accused of using ChatGPT were advised to gather notes and outlines as evidence of their writing process~\cite{wm_gorichanaz2023_accused}.

Accounts of the division of labor can help readers interpret AI involvement. Interviews with news readers identify preferences for accounts that go beyond a byline to explain which tasks AI performed, how journalists reviewed its output, and who remains accountable~\cite{wm_zier2026_byline}. Readers infer workflows ranging from human drafting with automated proofreading to AI generation followed by human review, sometimes assuming extensive automation from a description of assistance~\cite{wm_rae2024_perceptions,wm_bienaime2025_bylines}. Because process information can change evaluations~\cite{wm_haupt2025_control,wm_toff2025_disclosure}, how involvement is evidenced matters. Detectors infer AI use, provenance systems document creation and revision, watermarks encode detectable signals, and labels communicate involvement to readers~\cite{wm_wittenberg2024_labeling,wm_kusters2026_disclosures,wm_liang2023_detectors}.

\subsection{Making AI Involvement Legible: Detection, Labels, and Watermarks}
\label{sec:rw-detection-labels-watermarks}
Output-based detectors infer human or machine origin from linguistic regularities, model probabilities, or learned representations~\cite{wm_fraser2025_detectability,wm_fariello2025_detection,wm_xiang2026_detection}. These features may not be transparent to readers of the verdict. The reliability of these classifications depends on the language, domain, and whether AI generated new text or rephrased existing material~\cite{wm_schaaff2024_classification}. High performance within a dataset can decline when a detector encounters a different generator or domain~\cite{wm_ardeshirifar2025_comparison,wm_fraser2025_detectability}. Editing changes the evidence on which those classifications rely. Evaluations report both false positives and false negatives, with performance worsening under translation and obfuscation~\cite{wm_weberwulff2023_testing}. Meaning-preserving paraphrasing likewise reduces detection rates across multiple tools~\cite{wm_krishna2023_paraphrasing}. A detector's verdict is therefore a conditional inference about source, not a record of the writing process.

Watermark detection tests for a deliberately embedded signal, providing evidence that a text contains watermarked model output~\cite{wm_liu2024_watermark_survey,wm_zhao2025_watermark_sok}. A scheme can favor reproducible token subsets or coordinate sampling with a key, enabling statistical tests for the resulting pattern~\cite{wm_kirchenbauer2023_watermark,wm_kuditipudi2024_distortion,wm_dathathri2024_scalable}. Robustness depends on the edit and on how much of the watermarked text survives. Paraphrasing can weaken detection~\cite{wm_krishna2023_paraphrasing,wm_piet2025_mark}, although experiments with human and machine paraphrases show that surviving fragments can retain a detectable signal when enough tokens are observed~\cite{wm_kirchenbauer2024_reliability}.

Who can verify a mark depends on access to the required keys or detection tools. SynthID-Text supports detection without running the underlying LLM but requires the watermarking key, preventing independent checks by writers without the key or detector access~\cite{wm_dathathri2024_scalable}.
Kirchenbauer et al. describe both public verification and a private, secret-key mode with a provider-operated API~\cite{wm_kirchenbauer2023_watermark}.
These evaluations leave open what a positive result means for the people whose texts carry the mark, a concern reflected in calls to study perceptions and trust~\cite{wm_lalai2025_taxonomy,wm_nature2024_watermark_editorial}.

Labels and provenance interfaces shape how production evidence enters evaluation. Process-based labels describe how content was produced, while impact-based labels address its potential to mislead or harm~\cite{wm_wittenberg2024_labeling}. These purposes can come apart because information about production does not establish whether content is true. Label designs differ in perceived clarity and trustworthiness. Hazardous wording, unfamiliar icons, and intrusive placement can complicate interpretation~\cite{wm_gamage2025_labels}. In focus groups, participants prefer ``AI-modified'' descriptions when human input remains salient and ``AI-generated'' or ``AI-created'' descriptions for perceived full automation~\cite{wm_jung2025_generated_modified}. They can interpret self-disclosure as transparency and platform-applied labels as evidence of concealment~\cite{wm_jung2025_generated_modified}. These judgments concern both the work and the apparent conduct of its creator. Changing a source label while holding content constant alters trust and attention, showing that labels direct scrutiny~\cite{wm_sun2026_label_effects}. Provenance interfaces offer further evidence through content origins and editing histories~\cite{wm_feng2023_provenance,wm_moruzzi2025_authenticities}. Yet incomplete or invalid records can lower trust and perceived accuracy even for authentic media when users conflate record credibility with content credibility~\cite{wm_feng2023_provenance}. The guiding principles of the Coalition for Content Provenance and Authenticity (C2PA) limit verification to the association, structure, and integrity of provenance assertions, excluding judgments about whether provenance data is good or bad~\cite{wm_c2pa_principles}. Creative practitioners additionally consider intentions, AI use, and the contexts in which authenticity matters~\cite{wm_moruzzi2025_authenticities,wm_burrus2024_unmasking}. Provenance thus supplies evidence whose significance for evaluating a work requires interpretation.

Claude's watermark illustrates the separation between detection, verification access, and evaluative significance. The signal marks generation and heavy editing alike. Light proofreading may yield too few model-chosen words for detection, while an absent mark cannot establish human authorship or rule out another system~\cite{wm_anthropic2026_watermark}. Anthropic's later September 1 update specifies a private-preview detection API for eligible organizations. Writers without this access cannot independently check the mark~\cite{wm_anthropic2026_watermark}.
In a security and engineering study of the Claude controversy, \citet{wm_nemecek2026_verification} used an open-source implementation of SynthID-Text on two open-weight models to measure output quality and watermark detectability.
Anthropic introduced watermarking in response to Article~50(2) of the EU AI Act~\cite{wm_anthropic2026_support,wm_anthropic2026_watermark}, which requires providers to mark synthetic text outputs in a machine-readable format and ensure they are detectable as artificially generated or manipulated, with exemptions for standard editing or assistance that does not substantially alter inputs or their semantics~\cite{wm_eu2024_ai_act,wm_ec2026_transparency_faq}.
The European Commission's voluntary Code of Practice gives providers guidance on how to mark these outputs~\cite{wm_ec2026_marking_code}.
These technical, organizational, and regulatory boundaries determine different aspects of visible AI involvement without settling its significance for authorship, legitimacy, responsibility, or appropriate use.

\subsection{From Technical Signals to Social Meaning}
\label{sec:rw-social-meaning}
Sensemaking involves drawing on available cues to construct plausible accounts of ambiguous situations~\cite{wm_weick1995_sensemaking}.
People interpret technical traces through partial observations, prior knowledge, and expectations~\cite{wm_rader2015_beliefs,wm_eslami2015_invisible,wm_devito2018_formation}. Both displayed and missing information matter.
Users offer different explanations for similar feed behavior~\cite{wm_rader2015_beliefs}. They can attribute algorithmically hidden posts to friends' decisions to exclude them, and seeing previously hidden posts can reveal the algorithm's role in that apparent social distance~\cite{wm_eslami2015_invisible}. DeVito et al.~\cite{wm_devito2018_formation} show how folk theories organize such observations into provisional accounts of system operation and consequences. Their participants draw on experience, experimentation, friends' explanations, news, and documentation. Users combine and check information across sources while pursuing self-presentation goals. They may revise their accounts as evidence changes or defend them through selective incorporation. Meaning therefore depends on the experiences and comparisons through which people make a signal intelligible.

Interpretations connect system operation to expectations about its proper role and possible responses~\citetext{\citealp{wm_bucher2017_imaginary,wm_devito2017_riptwitter}, \citealp{wm_li2026_ai_slop}, \citealp{wm_vyas2006_affordance}}. Bucher's algorithmic imaginary includes ideas about ``what algorithms are, what they should be''~\cite[p.~40]{wm_bucher2017_imaginary}. Users may adjust posting, liking, and commenting to influence visibility despite limited knowledge of the underlying algorithm~\cite{wm_bucher2017_imaginary}.
In an experiment simulating Facebook account suspensions, some participants used their appeals to question the purpose of content moderation itself~\cite{wm_vaccaro2020_appeals}.
Designers, users, and communities may interpret the same technology in different~ways~\citetext{\citealp{wm_bappy2025_centralized_trust}, \citealp{wm_sengers2006_interpretation}}. The possibilities for action that people perceive depend in part on how the technology fits into their existing practices~\citetext{\citealp{wm_seo2026_technology_redux}, \citealp{wm_vyas2006_affordance}}.
During \#RIPTwitter, anticipated violations of valued platform features organized resistance to a rumored algorithmic timeline, and more specific folk theories accompanied more specific reactions~\cite{wm_devito2017_riptwitter}. This association connects explanations and reactions without demonstrating that one causes the other. Responses to algorithmic harm additionally include investigation, criticism, refusal, obfuscation~\cite{wm_lai2026_soul}, and withdrawal, serving protection, pressure, or collective capacity-building~\cite{wm_devrio2024_responses}. Expressed evaluation must also be distinguished from enacted behavior. In a software-provider study, some users reported high levels of acceptance but did not use the software, whereas others frequently complained about it yet continued to use it~\cite{wm_ciriello2023_yea}. An interpretation can thus supply grounds for a proposed response without showing that it was carried out.{\hyphenpenalty=400\par}

Public controversy makes these interpretations open to challenge by people who attach different concerns and consequences to the same technical arrangement. Interpretative flexibility connects an artifact's meanings with the problems and solutions recognized by different social groups~\cite{wm_pinch1984_construction}. Controversy analysis examines how issues form through public engagement, with platforms and research instruments helping constitute what becomes observable~\cite{wm_marres2015_issues}. Online discussion therefore cannot be treated as a neutral record of preexisting opinion.
HCI research has examined how publics form around shared concerns and how infrastructures enable collective action~\cite{wm_disalvo2014_publicthings,wm_ledantec2017_collective}.
Two empirical cases show what such discussions make observable. The 2020 protests against the grading algorithm of England's exam regulator, Ofqual, show how an algorithm can become a target for contesting sociotechnical injustice and institutional responsibility~\cite{wm_benjamin2022_resistance}. In Reddit discussions of dark patterns in Indian digital markets, participants invoke experiences, challenge descriptions, recommend complaints or exit, and dispute whether practices constitute manipulation or ordinary business~\cite{wm_sharma2026_darkpatterns}. These exchanges followed contrasting trajectories as participants raised and escalated concerns or normalized the practices and countered criticism~\cite{wm_sharma2026_darkpatterns}. Both cases connect interpretations to responses, while Sharma~\cite{wm_sharma2026_darkpatterns} specifically examines how legitimacy is negotiated within exchanges. Public discussion thus exposes how participants state and challenge accounts of what a system does, whose circumstances matter, and what obligations follow.

The social significance of a detectable AI trace emerges through interpretation. Label experiments estimate responses to specified cues~\cite{wm_gamage2025_labels,wm_sun2026_label_effects}, while focus groups and interviews recover interpretations and the experiences informing them~\cite{wm_jung2025_generated_modified,wm_devito2018_formation}. These approaches do not by themselves show how interlocutors challenge and revise claims in an unfolding controversy. Studies of algorithmic backlash and dark-pattern controversy already connect \mbox{interpretations} with contested responses~\citetext{\citealp{wm_devito2017_riptwitter}, \citealp{wm_lai2026_keep4o}, \citealp{wm_sharma2026_darkpatterns}}. In those cases, participants dispute a platform's treatment of its users.
We build on this work by examining the public discussion over Anthropic's proposed watermark for Claude. In this setting, a third party, such as a course instructor or a journal editor, could use a detection result to evaluate a writer's work.
According to Anthropic, a positive result can arise both when Claude drafts a text and when it heavily edits a human draft~\cite{wm_anthropic2026_watermark}.
On its own, such a result leaves open what readers should conclude about a writer's contribution or honesty.
To understand which aspects of the proposal mattered to participants and why, we follow the discussion as it unfolded in posts and replies on X.

\noindent\textbf{RQ1:} \textit{What issues structured public discussion of the proposed AI watermark?}

\noindent\textbf{RQ2:} \textit{Through what recurring interpretive practices did participants make sense of what the watermark could signify?}

\noindent\textbf{RQ3:} \textit{How were these interpretations articulated with different normative responses to watermarking?}
\section{Methods}
\label{sec:methods}
\label{sec:research-design}
\begin{figure*}[htbp]
\centering
\includegraphics[width=\linewidth,height=.78\textheight,keepaspectratio]{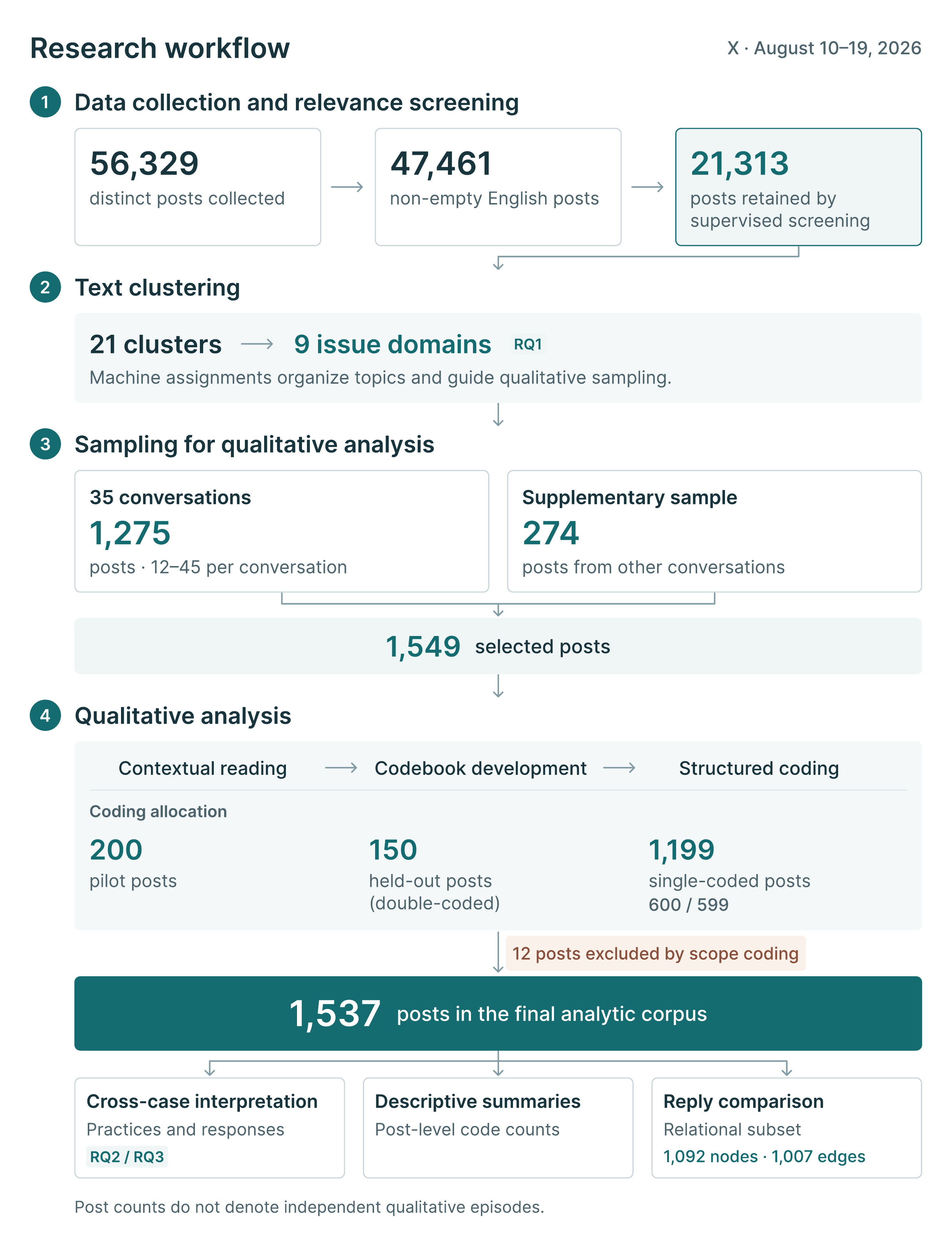}
\caption{Research Workflow and Corpus Construction (created in Figma).} 
\label{fig:wm-corpus-flow}
\Description{Four stages connect the initial 56,329 distinct posts to the final analytic corpus. Screening retained 21,313 of 47,461 non-empty English posts. Clustering produced 21 clusters in nine issue domains. Sampling combined 1,275 posts from 35 conversations with 274 supplementary posts. Coding covered 200 pilot posts, 150 held-out posts independently coded by both coders, and 1,199 single-coded posts. Twelve scope exclusions left 1,537 posts for cross-case interpretation, descriptive summaries, and a reply comparison with 1,092 nodes and 1,007 edges.}
\end{figure*}

To examine how participants made sense of Claude's proposed text watermark, we combined computational clustering with qualitative analysis. Figure~\ref{fig:wm-corpus-flow} summarizes the research design. Clustering mapped the issues in the relevance-screened corpus (RQ1) and guided our selection of posts and conversations for close reading. Drawing on controversy analysis~\cite{wm_marres2015_issues}, we read the selected posts in their available conversational context to examine how participants made and challenged claims about the watermark. Using the text of the posts, analytic memos, and post-level codes, we compared participants' arguments across posts and exchanges. These comparisons helped us identify four recurring interpretive practices (RQ2) and trace how participants used them to justify different normative responses (RQ3).

\subsection{Data Collection and Relevance Screening}
\label{sec:data-collection}
\label{sec:screening}
Using TwitterAPI.io~\cite{wm_twitterapiio}, we searched for ``Claude watermark'' in public X posts dated August 10--19, 2026 (UTC). This window spanned the watermark announcement and early responses, including the circulation of proposed removal tools~\cite{wm_techcrunch2026_announce,wm_wired2026_workarounds}. The initial search returned 6,016 distinct posts. We then collected linked replies and quote posts and retained source posts embedded in quote or repost records. After deduplication, the collection contained 56,329 distinct post IDs. The analysis used post text as well as reply and quote links; attached images and videos were not analyzed (Appendix~\ref{app:wm-collection}).

We limited relevance screening to the 47,461 non-empty posts that the API labeled as English. A post qualified as relevant if its own text made an interpretable contribution to discussion of Claude or Anthropic text watermarking, AI involvement in writing, disclosure, detection, authorship, or related social and institutional consequences. Text from parent posts, quoted posts, or linked articles could clarify what the post referred to, but could not make an otherwise uninformative post relevant (Table~\ref{tab:wm-screening-codebook}, Panel A).

For human labeling, we set the reference sample size at 475 posts (1\% of the full screening population, rounded up).
After excluding 280 posts seen in a preliminary coding exercise, we drew the sample at random without replacement, with no additional restrictions on post length.
Two coders independently labeled the sampled posts and agreed on 454 posts (95.6\%). They resolved the 21 disagreements through discussion. The resulting reference set contained 215 relevant and 260 non-relevant posts.

To limit screening costs, we trained and evaluated classifiers on the reference set.
Each classifier used a \texttt{text-embedding-3-large} embedding~\cite{wm_openai_embeddings} of the post and its available context, along with structural features such as reply and quote status.
Six classifier families were compared in scikit-learn~\cite{wm_pedregosa2011} using nested, stratified cross-validation, with posts from the same conversation kept together at both levels.
Hyperparameters were tuned in the inner folds, and performance was estimated on held-out conversations in the outer folds. The support vector machine with a radial basis function kernel~\cite{wm_cortes1995} had the highest pooled out-of-fold \textit{F1} (.899), with \textit{precision} = .910, \textit{recall} = .888, and \textit{ROC-AUC} = .961.
We refit the selected model on all 475 posts with their final reference labels. It classified 21,313 of the 47,461 posts as relevant.

Appendix~\ref{app:wm-screening} gives the validation procedure, model comparison, and selection rationale.

\subsection{Text Clustering}
\label{sec:clustering}
\label{sec:issue-mapping}
To map what participants discussed (RQ1), we used\hspace{0pt plus 4em}\allowbreak\space MiniBatchKMeans~\cite{wm_pedregosa2011,wm_sculley2010} to cluster the 21,313 posts classified as relevant.
Before clustering, principal component analysis (PCA) reduced the dimensionality of the contextual embeddings from relevance screening.
Each conversation received equal total weight during clustering to reduce the influence of large threads.
A 21-cluster solution was selected based on separation and stability diagnostics (Table~\ref{tab:wm-cluster-settings}).
We used distinctive terms and representative posts to label the clusters and group them into nine issue domains (Table~\ref{tab:wm-topic-examples-v2} and Appendix~\ref{app:wm-clustering}).
The resulting issue map guided our selection of conversations and individual posts for close reading (Section~\ref{sec:qualitative-corpus}). We developed our account of the interpretive practices through qualitative analysis of the selected material (Section~\ref{sec:structured-coding}).

\subsection{Sampling for Qualitative Analysis}
\label{sec:qualitative-corpus}
Purposive sampling across issue domains yielded a set of conversations and a supplementary set of individual posts~\cite{wm_palinkas2015}.
The conversation sample allowed us to read claims about the watermark alongside the replies they received.
After deduplicating posts by text, we grouped eligible conversations by dominant issue domain.
Within each domain, conversations were ranked using a score based on the number of distinct authors, mean post length, and the number of issue domains represented in each conversation.
We randomly selected 35 conversations from the top-ranked candidate pools using quotas for seven domains.
In total, these conversations contributed 1,275 selected posts (12--45 per conversation).

To broaden the range of arguments for close reading, we sampled 274 additional posts from other conversations.
Quotas covered 20 clusters, including the two humor clusters, which received no conversation quota. Eligible posts had to contain at least 20 words in their own text.
Within each cluster, part of the quota was reserved for posts with low-confidence cluster assignments.
The combined sample comprised 1,549 distinct posts for comparing arguments across conversations (Appendix~\ref{app:wm-sampling}).

We coded each sampled post's own claims and positions, using available parent and quoted text to understand what the post was responding to. The selected posts captured only portions of the original conversations. Appendix~\ref{app:wm-sampling} describes the available context and how gaps affected interpretation.

\subsection{Qualitative Analysis}
\label{sec:structured-coding}
\label{sec:interpretive-practices}
\label{sec:normative-responses}
\label{sec:normative-matrix}
\label{sec:reply-network}

\subsubsection*{Contextual Reading and Codebook Development}
We began by reading the selected posts from each sampled conversation in chronological order and examining supplementary posts alongside their available context.
We coded a parent or quoted post as a separate post only if it was itself part of the 1,549-post sample (Appendix~\ref{app:wm-sampling}).
\mbox{Analytic} memos recorded emerging interpretations, passages that supported or challenged them, and possible coding distinctions~\cite{wm_saldana2021}.
We compared these observations across issue domains and used this first synthesis to draft the codebook.

Pilot coding on 200 posts informed successive revisions to the codebook.
In the final pilot round, the two coders independently coded the posts, and their disagreements were adjudicated through discussion.
The codebook was frozen before the held-out reliability test (Appendix~\ref{app:wm-coding}).
A worked example in Appendix~\ref{app:wm-qualitative} illustrates the analysis through an exchange, reading notes, recorded codes, and comparisons with other cases.

\subsubsection*{Structured Coding and Validation}
We manually coded all 1,549 sampled posts, including the pilot posts, for content, positions, substantive claims, and responses to other posts.
To address RQ3, the codebook distinguished each post's overall policy position from actions its author endorsed, proposed, or reported taking.
We used selected action codes to identify four nonexclusive response repertoires (Accept, Repair, Remove, and Exit), as detailed in Appendix~\ref{app:wm-responses}.

Using the frozen codebook, both coders independently coded 150 held-out posts. Reliability was calculated before adjudication.
The 1,199 posts outside the pilot and held-out sets were single-coded in nonoverlapping batches.
Nominal Krippendorff's \textit{alpha} ranged from .776 to .833 for primary content focus, policy position, primary responsibility attribution, and the reply-relation and interactional-move macro-categories~\cite{wm_krippendorff2018}.
We used Gwet's \textit{AC1}~\cite{wm_gwet2008} for imbalanced and sparse fields. It was .971 for scope and at least .80 for all 72 substantive binary codes with reported estimates.
Detailed coding rules and reliability results appear in Appendix~\ref{app:wm-coding}.
Scope coding excluded 12 posts that were off-topic or unusable for analysis.
The remaining 1,537 posts form the analytic corpus.

\subsubsection*{Developing the Interpretive Practices}
After structured coding, we returned to the posts and exchanges for a second cycle of analysis~\cite{wm_saldana2021}, drawing on the post-level codes, analytic memos, and first-round synthesis.
We compared arguments about the same issue or in support of the same policy position, examining the reasons participants gave and the claims that replies challenged.
Two posts, for example, accepted the policy for different reasons.
One argued that supplying the wording counted as writing.
The other treated resistance to watermarking as a sign of concealment.
This comparison helped us distinguish reasoning about contribution from judgments about honesty.
Other comparisons separated disputes over what detection could show from disputes over who could verify the watermark or act on the result.

From these comparisons, we developed our account of four interpretive practices, which we call \textit{Bounding the Trace}, \textit{Reconstructing Contribution}, \textit{Moralizing the Trace}, and \textit{Adjudicating the Trace} (Sections~\ref{sec:findings-bounding-the-trace}--\ref{sec:findings-adjudicating-the-trace}).
A single exchange could involve several practices.
For example, a reply could challenge a judgment about a writer's honesty by questioning whose contribution counted as writing.
The same practice could also support different responses to watermarking.
The practices capture patterns of reasoning across cases, which we illustrate through selected posts and exchanges.
Because a line of reasoning could extend across several posts, we examined the four practices in conversational context. We did not count occurrences of the practices.
We report how many of the 1,537 posts in the analytic corpus received each selected code.
Appendix~\ref{app:wm-qualitative} shows the textual comparisons supporting the distinctions among the four practices.

\subsubsection*{Descriptive Summaries and Reply Comparison}
Using the post-level codes, we summarized content focus, policy positions, and responses as counts and proportions (Appendices~\ref{app:wm-focus-evidence}--\ref{app:wm-response-evidence}).
Our reply analysis used 1,007 parent--reply pairs in the analytic corpus to compare each reply's policy position with that of its parent.
Appendix~\ref{app:wm-network} gives the pairing rules, and Appendix~\ref{app:wm-reply-evidence} reports the descriptive comparisons.

\subsection{Ethics and Scope}
\label{sec:ethics}
In reporting the analysis, we omitted post authors' usernames and handles and used P labels for excerpts (e.g., P1). Each label identifies a post, and we sometimes use it as shorthand for the person who wrote that post.
Verbatim quotations from public posts can still make authors identifiable~\cite{wm_franzke2020,wm_fiesler2018_twitter_ethics}, so we retained original wording only where it mattered to the analysis.
Post IDs and URLs were kept in restricted working files for context verification and are not shared.
We did not infer demographics from profile attributes.

The findings describe interpretations and stated responses in English-language public discussion on X around the announcement of Claude's proposed text watermark.
Descriptions of writing workflows, tests, and institutional consequences reflect what participants reported or expected.
This study did not independently evaluate detector performance or verify whether proposed or self-reported actions took place.
\section{Findings}
\label{sec:findings}
Participants disputed what Claude's proposed watermark meant for authorship, honesty, and decisions about a writer's work.
Some participants treated a positive detection result as evidence that Claude likely helped produce a text. That still left open what Claude did and who should get credit (Sections~\ref{sec:findings-bounding-the-trace} and~\ref{sec:findings-reconstructing-contribution}).
Writers could disclose Claude's assistance and still object to what readers might infer about authorship from the watermark. Some supporters took accepting the watermark as a sign of honesty.
Under that standard, such an objection could be read as concealment (Section~\ref{sec:findings-moralizing-the-trace}).
Participants also worried that writers might be judged using evidence they could not check themselves (Section~\ref{sec:findings-adjudicating-the-trace}).

We clustered the 21,313 X posts classified as relevant and grouped the clusters into nine issue domains. The three largest domains by post count concerned authorship and editing, robustness and removal, and the watermark's mechanism and output quality (RQ1, Section~\ref{sec:findings-mapping-what-became-contestable}).
In the 1,537-post analytic corpus, posts with the same primary content focus expressed different positions on Anthropic's proposal to watermark Claude's output.

We identified four recurring interpretive practices by comparing arguments across posts and exchanges (RQ2):
\begin{enumerate}
    \item \textit{Bounding the Trace} concerned what a detection result could show about whether and how Claude contributed to a text (Section~\ref{sec:findings-bounding-the-trace}).
    \item \textit{Reconstructing Contribution} involved using accounts of the writing process to argue about which contributions counted as writing and who should receive credit for the draft or the finished text (Section~\ref{sec:findings-reconstructing-contribution}).
    \item \textit{Moralizing the Trace} linked judgments about writers' honesty to what they disclosed about AI use and whether they objected to the watermark (Section~\ref{sec:findings-moralizing-the-trace}).
    \item \textit{Adjudicating the Trace} raised questions about who could verify the watermark, how institutions should weigh a detection result, and who should have the authority to set rules or act on the result (Section~\ref{sec:findings-adjudicating-the-trace}).
\end{enumerate}
A single exchange could involve more than one practice.
The code counts in Sections~\ref{sec:findings-bounding-the-trace}--\ref{sec:findings-adjudicating-the-trace} give the number of posts in the analytic corpus that received each code.

Participants used similar interpretations of the watermark to justify different responses (acceptance, repair, watermark removal, or exit) and gave different reasons for the same kind of response (RQ3, Section~\ref{sec:findings-interpretations-in-contest}).

\begin{table*}[htbp]
\centering
\small
\caption{Issue Domains, Corpus Structure, and Illustrative Posts}
\label{tab:wm-topic-examples-v2}

\begin{tabular}{@{}
  >{\raggedright\arraybackslash}p{0.23\textwidth}
  rrrr
  >{\raggedright\arraybackslash}p{0.227\textwidth}
  >{\raggedright\arraybackslash}p{0.21\textwidth}
  @{}}
\toprule
\textbf{Issue domain} &
\textbf{\shortstack[r]{Posts\\$n$ (\%)}} &
\textbf{\shortstack[r]{Conv.-\\balanced\\\%}} &
\textbf{\shortstack[r]{Conv.\\count}} &
\textbf{\shortstack[r]{Posts\\per conv.}} &
\textbf{Illustrative excerpt} &
\textbf{Related findings} \\
\midrule
T05: Authorship, editing, and co-creation\newline (4 clusters) &
\begin{tabular}[t]{@{}r@{}}4,850\\(22.8\%)\end{tabular} &
12.6 & 751 & 6.5 &
``\textit{Claude touched this and Claude wrote this are not the same thing.}'' (\textsf{P1}) &
Reconstructing Contribution (Section~\ref{sec:findings-reconstructing-contribution}) \\
\addlinespace[3pt]

T03: Robustness, evasion, and removal\newline (2 clusters) &
\begin{tabular}[t]{@{}r@{}}4,578\\(21.5\%)\end{tabular} &
9.1 & 673 & 6.8 &
``\textit{you can simply pass it through a cheap local model to rewrite it.}'' (\textsf{P2}) &
Bounding the Trace (Section~\ref{sec:findings-bounding-the-trace}) \\
\addlinespace[3pt]

T02: Mechanism, detection, and output quality\newline (3 clusters) &
\begin{tabular}[t]{@{}r@{}}3,384\\(15.9\%)\end{tabular} &
11.2 & 702 & 4.8 &
``\textit{same distribution, different shuffle. can't detect it unless the key's there.}'' (\textsf{P3}) &
Bounding the Trace (Section~\ref{sec:findings-bounding-the-trace}) \\
\addlinespace[3pt]

T04: EU governance and extraterritoriality\newline (2 clusters) &
\begin{tabular}[t]{@{}r@{}}2,498\\(11.7\%)\end{tabular} &
8.3 & 544 & 4.6 &
``\textit{It is private rule-making with worldwide reach, triggered by one jurisdiction's law and then applied everywhere.}'' (\textsf{P4}) &
Adjudicating the Trace (Section~\ref{sec:findings-adjudicating-the-trace}) \\
\addlinespace[3pt]

T01: Rollout and factual reporting\newline (4 clusters) &
\begin{tabular}[t]{@{}r@{}}2,294\\(10.8\%)\end{tabular} &
28.6 & 1,355 & 1.7 &
``\textit{Anthropic now watermarks Claude's text output, and the mark travels through copy-paste.}'' (\textsf{P5}) &
-- \\
\addlinespace[3pt]

T07: Humor, brief reactions, and confusion\newline (2 clusters) &
\begin{tabular}[t]{@{}r@{}}1,529\\(7.2\%)\end{tabular} &
14.4 & 748 & 2.0 &
``\textit{So plagiarism has a birth certificate now.}'' (\textsf{P6}) &
-- \\
\addlinespace[3pt]

T06: Market backlash and model switching\newline (2 clusters) &
\begin{tabular}[t]{@{}r@{}}1,034\\(4.9\%)\end{tabular} &
5.8 & 399 & 2.6 &
``\textit{Canceled my sub.}'' (\textsf{P7}) &
Exit response (Section~\ref{sec:findings-interpretations-in-contest}) \\
\addlinespace[3pt]

T08: Industry and professional implications\newline (1 cluster) &
\begin{tabular}[t]{@{}r@{}}654\\(3.1\%)\end{tabular} &
5.0 & 291 & 2.2 &
``\textit{there's now a risk that courts simply reject all filings generated or edited by AI}'' (\textsf{P8}) &
Adjudicating the Trace (Section~\ref{sec:findings-adjudicating-the-trace}) \\
\addlinespace[3pt]

T09: Adjacent AI news and residual material\newline (1 cluster) &
\begin{tabular}[t]{@{}r@{}}492\\(2.3\%)\end{tabular} &
5.0 & 331 & 1.5 &
``\textit{basically everyone piling on Anthropic right now but they aren't the only one}'' (\textsf{P9}) &
-- \\
\bottomrule
\end{tabular}

\begin{flushleft}
\textit{Note.} Numeric columns summarize the 21,313 posts retained after relevance screening. Excerpts come from the 1,537-post analytic corpus. P labels identify individual posts. A dash indicates no linked analysis. Table~\ref{tab:cluster-map} maps T-coded domains to S-coded clusters.
Post shares sum to 100.2\% after rounding. Conversation-balanced shares give each conversation equal weight, split evenly among its posts. A conversation can count toward multiple domains. Posts per conversation is each domain's post count divided by its conversation count. The residual domain includes screening false positives.
\end{flushleft}
\end{table*}

\subsection{Mapping What Became Contestable}
\label{sec:findings-mapping-what-became-contestable}

We clustered the 21,313 X posts classified as relevant after screening and grouped the 21 resulting clusters into nine issue domains (RQ1, Table~\ref{tab:wm-topic-examples-v2}).
The three largest domains by post count, which account for 12,812 posts (60.1\% of the relevance-screened corpus), are authorship and editing (22.8\%), robustness and removal (21.5\%), and the watermark's mechanism and output quality (15.9\%).
The other six are rollout reporting, EU governance, market backlash and model switching, professional implications, humor and brief reactions, and a residual domain that includes adjacent AI news.
The illustrative excerpts in Table~\ref{tab:wm-topic-examples-v2} come from the 1,537-post analytic corpus. The final column points to the sections that discuss selected examples in context.

Rollout reporting appears in more conversations than any other issue domain. It ranks fifth by post count (10.8\%) and first when each conversation receives equal total weight (28.6\% of the weighted total, Table~\ref{tab:wm-topic-examples-v2}). It appears in 1,355 conversations, with an average of 1.7 rollout posts in each. The two largest domains by post count appear in fewer conversations and have more posts per conversation. Authorship and editing averages 6.5 posts per conversation across the 751 conversations where it appears. Robustness and removal averages 6.8 across 673 conversations.
These figures describe how machine-assigned issue domains were distributed across posts and conversations in the relevance-screened X corpus (Appendices~\ref{app:wm-screening} and~\ref{app:wm-clustering}).
They do not establish which issues drew the most sustained discussion across the platform.

Posts with the same hand-coded primary content focus take different positions on the proposed policy. Among the 214 posts hand-coded as primarily about authorship and ownership, 32 accept the policy, 106 oppose it, and 9 support its goal and call for changes to its implementation. The remaining 67 are coded as neutral or unclear (63) or mixed or conditional (4). The same policy position also appears across different content categories. Opposition occurs under every primary content focus, including 122 posts about mechanism and output quality, 109 about governance and authority, and 106 about authorship and ownership (Appendix~\ref{app:wm-focus-evidence}, Table~\ref{tab:focus-position}). A policy-position code records a post's overall stance on the proposal, leaving open which parts of the policy the author supports or objects to and why. Sections~\ref{sec:findings-bounding-the-trace}--\ref{sec:findings-adjudicating-the-trace} examine the reasons participants gave, including what they thought the watermark could show and how they expected others to use a detection result (RQ2).

\subsection{\textit{Bounding the Trace}: What Detection Establishes}
\label{sec:findings-bounding-the-trace}

Participants drew on technical explanations and reported tests to assess what the watermark could tell them about how a text was produced.
We call this reasoning about the limits of detection \textit{Bounding the Trace} (RQ2).
Participants disagreed about whether watermarking could change what the model wrote. They also pointed out that writers needed the key or access to a detector to check their own text.
Across policy positions, some participants treated a positive detection result as evidence that Claude likely helped produce the text, leaving open how it had contributed.

Participants reasoned from a shared description of how the watermark works (Section~\ref{sec:rw-detection-labels-watermarks}). As Claude generates text, several words may fit at a given point, such as \textit{big} or \textit{large}.\footnote{The model's units, called tokens, may be whole words or pieces of words. The term ``words'' simplifies the explanation. Quotations and the discussion of source code retain ``token.''} In this account, a secret key held by the provider guides which word Claude picks. Across many choices, the model leaves a pattern in the text. This pattern is the watermark, a detectable \textit{trace} of Claude's involvement. A detector can use the key to check for that pattern. A positive detection result is evidence that Claude likely helped produce the text (\textsf{P3}, \textsf{P10}).

\paragraph{Reported tests and predictions left open whether watermarking altered what the model wrote.}
Participants disagreed about whether watermarking could change which scenes appeared in a story or introduce bugs in generated code.
One participant reports testing a tool that another participant had built with SynthID-Text, a published text watermarking method (Section~\ref{sec:rw-detection-labels-watermarks}).
The tester suspects that the main character's visit to a park appeared more often with the watermark on and reports, ``\textit{If I shut the watermark off, she never goes to the park}'' (\textsf{P11}).
The tool's developer reports a ``\textit{\textasciitilde{}30\% chance of a park either way}'' across 50 runs with the watermark on and 50 with it off (\textsf{P12}).
The similar reported rates made ordinary variation between runs a plausible explanation for the recurring scene.
The comparison used the developer's own tool, leaving open whether Claude's watermark would change which scenes appeared.

At some points in computer source code, only a few tokens (small units of text) are plausible next choices~\cite{wm_lee2024_sweet}.
One participant argues that steering the model away from those tokens could introduce a bug that a reader might have trouble tracing to watermarking.
As the post puts it, ``\textit{the next token is not a choice. It's a consequence}'' (\textsf{P13}).
Another expects the code at those points to stay the same because the model would have only one plausible next token. The post explains, ``\textit{the next token is near forced, so the key has nothing to steer}'' (\textsf{P10}).
Their different \textit{folk theories}~\cite{wm_devito2018_formation} about how watermarking works led to opposite predictions about whether it could introduce bugs in generated code.
In the analytic corpus, 349 posts (22.7\%) used technical reasoning to support a claim, and 23 (1.5\%) cited tests or demonstrations that their authors reported running (Table~\ref{tab:wm-supporting-codes}).

\paragraph{Writers could not test their own text without the watermark key or a detector.}
Replying to an explanation of how the key guides word choice, one participant describes detection as ``\textit{a capability someone else holds, not something you can run on your own text}'' (\textsf{P14}).
Without a detector, proposals to remove the watermark also went untested. Some participants suggested that changing the words while keeping the meaning might disrupt the watermark's pattern. One proposes running Claude's output through ``\textit{a cheap local model},'' a model on the writer's own computer (\textsf{P2}, Table~\ref{tab:wm-topic-examples-v2}).
Another participant describes work on ``\textit{meaning-preserving rewrite tools}'' and reports, ``\textit{Built a first cut overnight}'' (\textsf{P15}).
Neither post reports detection results before and after rewriting, leaving open whether a detector would still find the watermark.

\paragraph{A positive detection result suggested Claude was involved and left open what Claude did.}
One post summarizes that inference as ``\textit{Claude was likely involved somewhere}'' and closes with ``\textit{Provenance of processing is not provenance of authorship}'' (\textsf{P18}). The \textit{limited provenance} code records reasoning that treats a detection result as evidence of AI involvement and leaves questions about authorship, ownership, and deception open. The code appears in 100 posts (6.5\% of the analytic corpus) across all five policy-position categories.
Of those, 15 accept the policy, 14 take a repair position, and 28 oppose it.
Of the remaining 43 posts, 41 are coded as neutral or unclear and 2 as mixed or conditional (Table~\ref{tab:calibration-position}).

Two posts use this reading to justify different responses. An accepting post argues that the watermark ``\textit{identifies the tools you used to create the work}'' (\textsf{P19}). A post proposing a repair also treats the watermark as a record of tool use and asks for ``\textit{a new type of metadata to show the human judgement in the writing}'' (\textsf{P20}, Table~\ref{tab:wm-practice-response}). 
In these posts, \textit{Bounding the Trace} meant treating a positive detection result as evidence of Claude's likely involvement and leaving open what Claude did. Section~\ref{sec:findings-reconstructing-contribution} examines how participants used accounts of drafting, editing, and revision to decide which contributions counted as writing.

\subsection{\textit{Reconstructing Contribution}: What Counts as Writing and Authorship}
\label{sec:findings-reconstructing-contribution}
Participants drew on accounts of who developed the ideas, supplied the wording, and revised a draft to debate what counted as writing and who should receive authorship credit if the finished text carried Claude's watermark. We identify this interpretive practice as \textit{Reconstructing Contribution} (RQ2).

\paragraph{Writers' accounts showed how they divided the work between themselves and Claude.}
What the writer had already done mattered when judging Claude's contribution.
A fiction writer describes the sequence as ``\textit{I dictate my thoughts and let it write a draft from my words. Then I edit}'' (\textsf{P21}).
A writer discussing an appellate brief plans to use Claude to format a draft they have already written and explains, ``\textit{I drafted one but suck at formatting so I'll let Claude do that instead of a paralegal}'' (\textsf{P22}).
In the analytic corpus, 113 posts (7.4\%) used personal, professional, or workflow experience to support a claim (Table~\ref{tab:wm-supporting-codes}).

\paragraph{Participants used \textit{polishing} to mean correcting errors or supplying wording.}
Whether polishing counted as writing depended on which task the term described. In one discussion, a writer asks who would get credit for a text if the writer did most of the thinking and drafting and then asked Claude to polish it. One reply treats polishing as rewriting. Responding to that reply, \textsf{P24} gives fixing typos and grammar as examples of polishing. If those corrections made Claude an author, the post argues, human copy editors ``\textit{should have primary (or shared) authorship}'' (\textsf{P24}). In the analogy, the copy editor corrects the wording and the writer retains authorship of the text. \textsf{P25} responds directly to the initial post and treats what the writer calls polishing as writing, arguing, ``\textit{The ideas may be yours, but the writing is not}'' (\textsf{P25}). \textsf{P24} treats correcting the writer's wording as editing. \textsf{P25} treats supplying the wording as writing, even when the ideas come from the writer. In the analytic corpus, 36 posts distinguish making creative decisions from carrying them out (Table~\ref{tab:calibration-position}).

\paragraph{Credit for the draft left authorship of the finished work open.}
Credit can refer to different stages of the same work. \textsf{P21} says Claude produced the draft and calls the finished piece ``\textit{my work}.'' Applying \textsf{P25}'s criterion to that account would give Claude credit for writing the draft. \textsf{P21}'s claim concerns the piece after editing. The comparison shows why an attribution needs to specify which contribution it credits.

The distinction between editing and writing also mattered for what writers should tell readers. \textsf{P1}'s parent post, which is outside the analytic corpus, raises a concern about AI copy editing. In reply, \textsf{P1} distinguishes a text Claude touched from a text Claude wrote (Table~\ref{tab:wm-topic-examples-v2}). The reply accepts that AI use may warrant ``\textit{some sort of disclaimer}'' and rejects the inference that detecting Claude's involvement establishes AI authorship (\textsf{P1}). 
Sixty-one posts distinguish a text Claude touched from one it wrote, and 95 distinguish degrees of assistance. Both distinctions appear in posts that accept the policy, take a repair position, or oppose it (Table~\ref{tab:calibration-position}), so neither belongs to a single policy position.

In these disputes, judgments about credit depended on what counted as writing and whether the attribution concerned the draft or the finished work. Those judgments also shaped what participants thought writers should disclose to readers about their AI assistance (Section~\ref{sec:findings-moralizing-the-trace}).

\subsection{\textit{Moralizing the Trace}: Honesty, Disclosure, and Legitimate Assistance}
\label{sec:findings-moralizing-the-trace}

Some supporters interpreted objections to the watermark as attempts to conceal AI use. Others challenged this inference by pointing out that a writer could disclose AI assistance and still object to the watermark because readers might take it to mean that Claude wrote the text. We identify this use of disclosure and objection to judge writers' honesty as \textit{Moralizing the Trace} (RQ2).

\paragraph{Some supporters treated accepting the watermark as a test of honesty.}
These supporters reasoned in three steps. First, a writer should disclose the model's contribution. Second, a writer who is unwilling to have their text watermarked therefore appears to be concealing that contribution. Third, a watermark that exposes such concealment protects honesty. One participant asks why AI should not identify its own output and attributes objections to people who want to ``\textit{pass its output off as your work}'' (\textsf{P26}).
Commenting on a quoted technical post, \textsf{P27} argues that writers who are comfortable with their use of AI should also be comfortable with the watermark because ``\textit{there shouldn't be anything to hide in that case}'' (\textsf{P27}). The post suggests fully rewriting the text or forgoing AI if the writer is uncomfortable with the watermark. The provider would apply the watermark regardless of what a writer chose to disclose. For these supporters, the writer's reaction to having their text watermarked became grounds for judging their honesty. The \textit{authorship/honesty signal} code records claims that the watermark is a legitimate indicator of AI writing, cheating, or nondisclosure. It appears in 83 posts (5.4\%, Table~\ref{tab:calibration-position}).

Critics argued that the watermark could shift the burden of defending authorship onto the writer. One participant anticipates that writers would have to show that their ideas were their own, describing a situation in which ``\textit{a person is deemed guilty unless proven otherwise}'' (\textsf{P33}). The \textit{self-incrimination} code captures this concern and other readings of the watermark as evidence against the writer or their claim to copyright protection. It appears in 72 posts (4.7\%, Table~\ref{tab:calibration-position}).

\paragraph{Writers could disclose how they used AI and object to what the watermark implied about authorship.}
In \textsf{P28}, a writer discloses their AI use and explains why they object to the watermark. The parent post mocks people it portrays as worried about losing the ability to pass AI writing off as their own. In reply, the writer states, ``\textit{AI is assistive technology for me}.'' The writer describes dictating, working in a text file and in Scrivener, and proofreading with Claude, then insists, ``\textit{It's MY writing}.'' The writer contrasts this use with that of people they call ``\textit{slop merchants}'' and adds, ``\textit{I care about being branded with the same watermark}'' (\textsf{P28}). The objection concerns what readers might infer if a text proofread by Claude and raw model output carry the same watermark. By specifying Claude's role in the same reply, \textsf{P28} challenges the parent post's inference that objecting to the watermark signals concealment (Appendix~\ref{app:wm-worked-example}).

\textsf{P23} raises a similar concern about how readers might classify a text after a writer rewrites it by hand. Replying to \textsf{P27}'s suggestion to rewrite, the post imagines ``\textit{someone who drafted with a model then rewrote every line by hand}'' who ``\textit{still trips the watermark, even though the finished piece is mostly their own work}'' (\textsf{P23}). The example assumes that the watermark survives the rewrite. Under that premise, a positive detection result could indicate that the model had helped produce the text.
In both examples, AI use is explicit, and the objection concerns how the finished text would be classified.

\paragraph{Some repair posts asked to change what a disclosure says.}
Repair-oriented posts distinguished the goal of transparency from how the policy would achieve it. Thirty-seven posts hold a repair policy position, which combines support for a transparency or provenance goal with a call to change how the policy is implemented (Appendices~\ref{app:wm-responses} and~\ref{app:wm-response-evidence}). \textsf{P1} proposes a disclaimer that could acknowledge Claude's editing assistance and preserve the distinction between editing a text and writing it (Section~\ref{sec:findings-reconstructing-contribution}). A related repair would preserve disclosure through visible labels that writers could check themselves (\textsf{P29}, Section~\ref{sec:findings-adjudicating-the-trace}).

Where accepting the watermark was treated as a sign of honesty, a writer who objected to how others might classify their text could face a second judgment about their motives for objecting. Participants also disputed who could verify the watermark and who should have authority to act on a detection result (Section~\ref{sec:findings-adjudicating-the-trace}).

\subsection{\textit{Adjudicating the Trace}: From Interpretation to Consequence}
\label{sec:findings-adjudicating-the-trace}

Participants disputed how institutions should use detection results to judge writers' work.
They asked who could verify the watermark and what a detection result could establish in an institutional decision. They also questioned what consequences could follow and who should set the rules.
These disputes make up what we term \textit{Adjudicating the Trace} (RQ2).
Participants who accepted the watermark or supported transparency also raised these questions.

\paragraph{Writers wanted to check the evidence used to judge their work.}
Participants anticipated that others might judge a writer's work using a detection result the writer could not check. A participant describes helping install Turnitin at a university and later receiving a similarity score on their own work as a graduate student. Drawing on those experiences, the participant says of Claude's watermark, ``\textit{My issue isn't that they're marking it. It's that only they can prove it's there}'' (\textsf{P29}). The post proposes public statements about how a text was produced and visible labels that writers could check. The proposals would preserve disclosure and let writers inspect the information for themselves.

\paragraph{Institutions would need to check the result and decide what it could show.}
Participants distinguished checking for the watermark from assessing what the result could establish in an institutional decision. A post about litigation separates ``\textit{the watermark exists}'' from ``\textit{we can prove it in court}'' and calls for a verification process that a court could scrutinize (\textsf{P30}). Another post argues that the watermark identifies where a text came from, ``\textit{not whether the citation inside it is real}'' (\textsf{P31}). \textsf{P30} asks whether the detection claim can be substantiated and challenged. \textsf{P31} asks whether a verified result would answer the question facing the evaluator. The evaluator would still have to check the citation even if the result indicated that Claude was involved. Twenty-eight posts in the analytic corpus distinguish a technical signal from evidence sufficient for institutional action (Table~\ref{tab:calibration-position}).

\paragraph{Both accurate and mistaken detections could lead to harm.}
Participants anticipated harm when an evaluator used an accurate result to reject a writer's work or acted on a false positive. One post anticipates courts rejecting filings generated or edited by AI regardless of their quality because of ``\textit{the stain of being AI affiliated}'' (\textsf{P8}). Another warns, ``\textit{False positives can end careers, and do other real harm}'' (\textsf{P32}). 
In both cases, the potential harm depends on how the evaluator uses the result. A detector with fewer false positives would lower the risk that \textsf{P32} describes. The concern that \textsf{P8} raises would remain wherever an evaluator treats AI involvement itself as disqualifying.

\paragraph{Support for transparency left open who should set the rules.}
Participants who supported transparency still questioned who should control how the watermark was applied and detected. The governance post in Table~\ref{tab:wm-topic-examples-v2} states, ``\textit{I support regulation and transparency. But regulation by a company is not regulation}'' (\textsf{P4}). The post objects to a commercial provider choosing the watermarking method, applying it across jurisdictions, and supplying the detection tools that schools, employers, and platforms would use. It argues that this regulatory role belongs to ``\textit{independent institutions}'' (\textsf{P4}). The distinction between a goal and its implementation (Section~\ref{sec:findings-moralizing-the-trace}) therefore extended to who should set the rules. Of the 175 posts focused primarily on governance and authority, 109 oppose the policy (62.3\%, Table~\ref{tab:focus-position}).

Even participants who accepted the watermark or supported transparency disputed how institutions should use detection results. \textsf{P29} proposes giving writers a way to check information about their work. \textsf{P4} proposes giving independent institutions the authority to set the rules. Both sought changes to the policy while supporting its transparency goal (Section~\ref{sec:findings-interpretations-in-contest}).

\subsection{From Interpretive Practices to Normative Responses}
\label{sec:findings-interpretations-in-contest}
Participants used similar interpretations of the watermark to justify different responses to the policy (RQ3). They also gave different reasons for the same kind of response.
Table~\ref{tab:wm-practice-response} illustrates how participants linked interpretations to responses across the four interpretive practices.
Replies challenged the evidence for those interpretations and the standards participants used to judge writers' work.

Of the 1,537 posts in the analytic corpus, 128 accept or normalize the policy (8.3\%), 43 propose a repair (2.8\%), 78 report or recommend removing the watermark (5.1\%), and 35 report leaving an AI provider or stopping AI use, or say they intend to do so (2.3\%). Reported or intended destinations include other commercial providers and open or local models. An opposing policy position appears in 66 of the 78 removal posts and 31 of the 35 exit posts. The counts reflect what participants stated in their posts, including proposals, conditional intentions, and self-reported actions. A post can express more than one response (Table~\ref{tab:response-repertoires}).

\paragraph{The same reading of a positive detection result supported different responses.}
\textsf{P19} and \textsf{P20} both treat a positive detection result as evidence of Claude's involvement (Section~\ref{sec:findings-bounding-the-trace}). \textsf{P19} accepts the watermark as a record of the tools used. \textsf{P20} asks for a record that would also show where the writer exercised judgment. The two participants differed over what the record should tell readers about how the text was written.

\paragraph{The same response rested on different reasons.}
Repair proposals addressed what a disclosure should say (\textsf{P1}), who should be able to check the evidence (\textsf{P29}), and who should set the rules (\textsf{P4}).
Governance and authority is the primary focus of 17 of the 43 posts proposing a repair (Table~\ref{tab:response-repertoires}).

Posts that reported leaving Claude or expressed an intention to leave also gave different reasons for that response. \textsf{P21} makes continued use conditional on whether others would classify the edited work as AI-generated: ``\textit{If that gets my work labeled AI, I'll use something else}'' (\textsf{P21}). \textsf{P7} reports canceling a subscription and objects to Anthropic's use of books for training and its plan to watermark generated output. The post concludes, ``\textit{Anthropic does not own the goddamn planet}'' (\textsf{P7}). 

\paragraph{Replies challenged the evidence and standards behind interpretations.}
Replies changed what participants could draw on to defend or challenge an interpretation. A reported comparison challenged the impression that watermarking had changed the output (\textsf{P12}, replying to \textsf{P11}). A hypothetical writing history challenged the inference that objecting to the watermark signaled concealment (\textsf{P23}, replying to \textsf{P27}). The copy-editor analogy (\textsf{P24}) and the account of proofreading with Claude (\textsf{P28}) challenged the standards for attributing authorship and judging honesty.

One reply shows the difference between revising a prediction and changing a policy position. A writer imagines copying part of a United Nations resolution retrieved through Claude and predicts, ``\textit{then presumably that would show up as what I was writing was AI}'' (\textsf{P16}). After checking how the watermark worked, the same writer replies, ``\textit{Actually ignore that. I've checked into how it works, and this wouldn't be affected. My mistake}'' (\textsf{P17}). The first post is coded as opposing the policy and the reply as neutral or unclear. The reply withdraws the prediction about retrieved text and leaves the writer's subsequent position on the policy unstated. Explicit self-correction appears in five posts in the analytic corpus (Table~\ref{tab:wm-supporting-codes}).

Parent posts and replies sometimes took different positions on the policy. Among replies to accepting posts, 87 of 171 (50.9\%) oppose the policy. Among replies to opposing posts, 43 of 410 (10.5\%) accept it (Table~\ref{tab:reply-transitions} and Figure~\ref{fig:wm-reply-positions}C). The counts describe the positions expressed in parent--reply pairs, and a post can appear in more than one pair. These pairings leave open whether anyone was persuaded or changed their mind.

Across these cases, participants justified their responses by arguing about what the watermark could show, how others might judge their work, and who should be able to verify a detection result or act on it.

\begin{table*}[htbp]
\centering
\small
\caption{Illustrative Links Between Practices and Responses}
\label{tab:wm-practice-response}
\begin{tabular}{@{}l>{\raggedright\arraybackslash}p{0.213\textwidth}>{\raggedright\arraybackslash}p{0.213\textwidth}>{\raggedright\arraybackslash}p{0.213\textwidth}>{\raggedright\arraybackslash}p{0.213\textwidth}@{}}
\toprule
\textbf{Response} & \textbf{Bounding\newline the Trace} & \textbf{Reconstructing\newline Contribution} & \textbf{Moralizing\newline the Trace} & \textbf{Adjudicating\newline the Trace} \\
\midrule
Accept & Marking identifies the tools used to create a work, as metadata does (\textsf{P19}). & Supplying the wording counts as writing and earns the model credit (\textsf{P25}). & Writers should disclose AI use, and objecting to the watermark implies concealment (\textsf{P26}, \textsf{P27}). & \textendash \\
\addlinespace[3pt]
Repair & Detection cannot distinguish drafting from heavy editing, prompting a proposal for metadata about human judgment (\textsf{P20}). & A disclaimer could acknowledge AI use without equating Claude's involvement with authorship (\textsf{P1}). & Honest disclosure depends on writers' ability to check it for themselves (\textsf{P29}). & Proposals include visible labels that writers can check (\textsf{P29}) and rule-setting by independent institutions (\textsf{P4}). \\
\addlinespace[3pt]
Remove & Rewriting the text with a local model (\textsf{P2}) or a meaning-preserving rewrite tool (\textsf{P15}) might disrupt the watermark. & \textendash & \textendash & \textendash \\
\addlinespace[3pt]
Exit & \textendash & A writer would switch tools if their edited work were labeled AI-generated (\textsf{P21}). & \textendash & A cancellation accompanies an objection to the provider's plan to watermark generated output (\textsf{P7}). \\
\bottomrule
\end{tabular}
\begin{flushleft}
\textit{Note.} Columns follow Sections~\ref{sec:findings-bounding-the-trace}--\ref{sec:findings-adjudicating-the-trace}. Cells summarize qualitative examples from the cited posts; they do not report frequencies. A dash indicates that no example is displayed in that cell and does not establish that the combination is absent.
\end{flushleft}
\end{table*}
\section{Discussion}
\label{sec:discussion}

Participants discussing the same issue took different positions on the proposed watermark (RQ1, Section~\ref{sec:findings-mapping-what-became-contestable}). They also used similar interpretations of the watermark to justify different responses to the policy (RQ3, Section~\ref{sec:findings-interpretations-in-contest}).
We draw on these findings and the four interpretive practices (RQ2, Sections~\ref{sec:findings-bounding-the-trace}--\ref{sec:findings-adjudicating-the-trace}) to develop three related arguments about how evidence of AI involvement can be used to judge writers and their work.

First, we argue that the standards for assigning authorship credit can themselves be contested. A record of contributions still leaves open how those contributions should count, so a writer can acknowledge Claude's involvement and question an authorship judgment (Section~\ref{sec:discussion-authorship}).
Second, some supporters treated acceptance of the provider's watermark as a sign of honesty. Under this expectation, objecting to what the watermark implied about authorship could invite suspicion of concealment even when the writer disclosed AI assistance (Section~\ref{sec:discussion-disclosure}).

These two arguments motivate our third claim that writers' agency includes participation in evaluation alongside control over composition. Writers should be able to examine the basis for a judgment, challenge how the evidence was used, and have their reasons considered by someone who can revise the judgment (Section~\ref{sec:discussion-agency}).
We relate these arguments to prior research on authorship credit, AI disclosure, and contestability, and consider how institutions and AI providers can support writers' agency when watermark evidence is used to evaluate writing (Section~\ref{sec:discussion-implications}).

\subsection{The Contested Standards of Authorship}
\label{sec:discussion-authorship}
In the debate over Claude's proposed watermark, participants' accounts of who drafted, edited, or revised a text did not settle what counted as writing or who deserved authorship credit.
In their proposal for contributorship, \citet{wm_rennie1997_contributorship} distinguish describing what each collaborator did from assessing the relative value of those contributions to the work as a whole.
Building on this distinction, we identify two contested dimensions of authorship attribution: (1) the nature of contributions (what counts as writing) and (2) the relative weight of contributions (how earlier contributions are weighed against subsequent revisions).

These judgments were open to dispute in part because a positive detection result left the type and extent of Claude's contribution unspecified.
In prior vignette studies, respondents judged authorship in scenarios that specified what a writing assistant did~\cite{wm_formosa2025_authorship,wm_he2025_credit}.
In our study, some participants across policy positions took a positive detection result as evidence that Claude likely helped produce a text (Section~\ref{sec:findings-bounding-the-trace}).
Our analysis shows how participants used accounts of writing and revision to question what evidence of AI involvement should establish about authorship.

First, participants disputed what counted as the same kind of work when they argued over what \textit{polishing} described.
\textsf{P24} argued that if fixing typos and grammar made Claude an author, human copy editors doing comparable work ``\textit{should have primary (or shared) authorship}.''
\textsf{P25}, replying to the original post, treated polishing as supplying the wording and argued, ``\textit{The ideas may be yours, but the writing is not}'' (Section~\ref{sec:findings-reconstructing-contribution}).
The copy-editor analogy tested whether the same authorship standard should apply to human and AI assistance. \citet{wm_mendoza2026_custody} also compares the roles of human editors and generative models.
In \citeauthor{wm_he2025_credit}'s survey, human partners received higher credit ratings than AI partners for the same described spelling-and-grammar task~\cite[Table~5]{wm_he2025_credit}.
In the watermark debate, the analogy depended on whether Claude had corrected existing wording or supplied it.
Treating these activities as equivalent would require further justification.

Second, knowing that Claude drafted an earlier version still leaves open how that contribution should count after a human rewrite.
\textsf{P23} imagined a writer who drafted with a model, rewrote every line by hand, and still triggered detection (Section~\ref{sec:findings-moralizing-the-trace}).
In \citeauthor{wm_formosa2025_authorship}'s vignettes, ratings of the human writer's authorship varied with the amount of lightly edited assistant text retained in the finished novel~\cite{wm_formosa2025_authorship}.
On \textsf{P23}'s premise, a writer could retain less of the model's wording while a positive detection result continued to indicate earlier AI involvement.
We read this hypothetical as asking how the model's earlier drafting should be weighed against the writer's revision when judging authorship of the finished text.

The watermark debate shows that the standards for assigning authorship credit can themselves be contested, and that a record of contributions does not settle them.
Prior work has proposed ways to document contributions, including adapting the Contributor Role Taxonomy (CRediT) to describe AI contributions~\cite{wm_draxler2024_ghostwriter}, structured attribution statements~\cite{wm_he2025_credit}, and media labels that would show traces of human editing~\cite{wm_zhang2026_ai_labels}.
HaLLMark's authors also propose sharing writing histories so that reviewers or publishers can check a work against their policies~\cite{wm_hoque2024_hallmark}.
An evaluator using a contribution record in an authorship dispute should explain why they treated particular activities as the same kind of work and how they weighed earlier drafting after a human rewrite. 
A writer can acknowledge Claude's involvement and still question how an evaluator weighed it in judging who authored the finished text.

\subsection{Disclosure as a Test of Honesty}
\label{sec:discussion-disclosure}

For some supporters, a writer's willingness to accept Claude's watermark served as a test of honesty about AI use.
\textsf{P26} attributed objections to people who wanted to pass Claude's output off as their own work, and \textsf{P27} wrote that ``\textit{there shouldn't be anything to hide in that case}'' (Section~\ref{sec:findings-moralizing-the-trace}). These posts were among the 83 that treated the watermark as an indicator of AI writing, cheating, or nondisclosure (Table~\ref{tab:calibration-position}).
The inference from a writer's objection to possible concealment parallels the reasoning behind some honesty tests reviewed by \citet{wm_wanek1999_integrity}, which use a person's stated attitudes to assess the likelihood of misconduct.
Prior studies found that people considered disclosure more necessary when writers received more extensive assistance or incorporated AI output directly into the text~\cite{wm_formosa2025_authorship,wm_fang2026_disclosure_necessity}. \citet{wm_jung2025_generated_modified} found that some focus group participants interpreted a platform-applied label as a sign of possible concealment when the creator had not disclosed AI use.
In the watermark controversy, a writer's objection could invite suspicion even when the writer had explained how they used Claude.

Other participants challenged this test. Writers could disclose what AI did in their work and use that disclosure to object to how the work would be classified. \textsf{P28} replied to a post that portrayed opponents of the watermark as trying to pass off AI output as their own. The writer described dictating the text and using Claude to proofread it, insisted ``\textit{It's MY writing},'' and objected to being ``\textit{branded with the same watermark}'' as people who publish raw model output (Section~\ref{sec:findings-moralizing-the-trace}). \textsf{P1} proposed a disclaimer that would acknowledge Claude's editing and preserve the distinction between editing a text and writing it (Section~\ref{sec:findings-reconstructing-contribution}). \citet{wm_altay2024_labels} found that participants tended to take an undefined ``AI-generated'' label on a headline to mean that AI had written the whole article. A participant in \citeauthor{wm_fang2026_disclosure_necessity}'s study worried that readers might overestimate how much AI had contributed even after an honest disclosure~\cite[p.~919]{wm_fang2026_disclosure_necessity}. In our data, 89 posts raised a related concern that a single label could obscure differences in how much AI contributed (Table~\ref{tab:calibration-position}).

When accepting the watermark was treated as a sign of honesty, a writer's objection could be interpreted as an attempt to hide their AI use, even when it came with an explicit account of that use.
An account explains conduct that others have questioned~\cite[p.~46]{wm_scott1968_accounts}. An audience's ``background expectancies''~\cite[p.~53]{wm_scott1968_accounts}, or taken-for-granted assumptions, shape whether it accepts that explanation.
We interpret the honesty test as tying honest disclosure to acceptance of the provider's watermark. Under this expectation, an objection to what the watermark implies about authorship could be read as a refusal to disclose AI involvement.
A similar inference appears in digital art communities, where refusing to draw live could be taken as evidence of AI use. Some accusers also treated apparent gaps in an artist's process video as grounds for further suspicion~\cite{wm_shen2026_ai_duidus}.
In those cases, the dispute concerned whether the artist had used AI. In the watermark debate, a writer could disclose AI assistance and dispute what that assistance meant for authorship.
Under the honesty test, a writer's account could count for less because it came with an objection.

The honesty test could make a writer's response to the watermark an additional basis for \textit{AI shaming}, alongside what others infer from the watermark itself. \citet{wm_sarkar2025_classist_slur} uses the term for practices in which actual or suspected AI use becomes a basis for negative judgments.
AI use can invite such judgments, and some workers report withholding disclosure for fear of them~\cite{wm_reif2025_social_penalty,wm_he2026_disclosure_barriers}.
\textsf{P28} disclosed AI use for proofreading, the same kind of disclosure that lowered trust in a job applicant in a vignette experiment~\cite[Study~9]{wm_schilke2025_disclosure_trust}. Under the honesty test, the objection itself could also invite suspicion of concealment.
Previous research has examined how AI disclosure affects perceptions of writers and how writers navigate its social costs. Our findings raise a further question: whether writers can challenge how their disclosed AI use is interpreted without their objections being treated as evidence of concealment. This question points to the role writers can play in evaluations of their work, which we examine in Section~\ref{sec:discussion-agency}.

\subsection{Writers' Agency in the Evaluation of Their Work}
\label{sec:discussion-agency}

We argue that writers' agency in AI-assisted writing extends beyond control over composition to their ability to challenge how others evaluate their work and have their reasons considered.
Research on agency in AI-assisted writing has examined writers' control over composition~\cite{wm_reza2025_cowriting,wm_carrera2026_agency}. The Claude watermark controversy raises a related concern: writers may control how they use AI to produce a text, yet have little say in how others classify or evaluate their work.
Writers' choices during composition can give them grounds for challenging an authorship judgment. To make that case, they may need access to the evidence used to judge their work.
Under the proposal, Anthropic would apply the watermark and control access to its detector~\cite{wm_anthropic2026_watermark}. Readers or institutions could decide how to use a detection result when evaluating a text.
\textsf{P29} worried that writers would have to rely on the provider to verify evidence that others might use to judge their work (Section~\ref{sec:findings-adjudicating-the-trace}).
Limits on access to evidence can leave people with little information on which to base a challenge~\cite{wm_lyons2021_contestability}. This is a material constraint on agency, which depends in part on the resources and power a person has to act~\cite{wm_bennett2023_agency}.

Giving writers access to verification would address one barrier to challenging a judgment. Two issues would remain.
First, a writer can accept that Claude contributed and still question how a detection result was used to make an authorship judgment (Section~\ref{sec:discussion-authorship}). Justifying that judgment requires explaining why the evidence supports it under the applicable standard~\cite{wm_henin2022_justifiability,wm_binns2018_public_reason}.
Twenty-eight posts made a related distinction between a technical signal and evidence sufficient for institutional action (Section~\ref{sec:findings-adjudicating-the-trace}).
Second, under the honesty test, an objection could itself give readers a reason to doubt a writer's account (Section~\ref{sec:discussion-disclosure}). A similar shift can occur in public-service appeals, where raising a challenge can expose an applicant's character to scrutiny~\cite{wm_karusala2024_contestability}.
If readers take an objection as a sign of concealment, they may discount the very account that explains why the writer disputes the authorship judgment.
Giving writers more information or a way to object still leaves open whether others will consider their reasons.

Fifty-eight posts raised procedural concerns such as notice, consent, appeal, or access to verification (Table~\ref{tab:wm-supporting-codes}).
Building on these concerns and prior work on contestability~\cite{wm_hirsch2017_contestability,wm_alfrink2023_contestable,wm_kaminski2021_contest_ai}, we propose three conditions for supporting writers' agency in the evaluation of their work:
\begin{enumerate}
    \item Writers should be able to examine the evidence, standards, and reasoning behind a judgment.
    \item They should have an opportunity to explain their contributions and challenge how the evidence was interpreted.
    \item Their reasons should be considered by someone with the authority to reconsider and revise the judgment when warranted.
\end{enumerate}

Meeting these conditions depends on writers' ability to explain their work and on evaluators' willingness and authority to respond.
These conditions are grounded in public arguments about the proposed watermark. How they would work in formal reviews by editors, teachers, or courts remains an open question.
Section~\ref{sec:discussion-implications} considers how institutions could put these conditions into practice when they use watermark evidence to evaluate writing.

\subsection{Practical Implications for Institutions and AI Providers}
\label{sec:discussion-implications}

We offer three recommendations for institutions that use watermark detection results to evaluate submitted work (e.g., universities assessing coursework and journals reviewing manuscripts). By \textit{evaluator}, we mean the person who makes the initial judgment, such as a course instructor or a handling editor. Each recommendation corresponds to one of the conditions for writers' agency in Section~\ref{sec:discussion-agency}. We also consider how AI providers could support institutional review through the detection reports they issue.

\paragraph{Explain what supports the proposed judgment.}
Participants worried that writers could be judged on a detection result without being able to verify whether their text carried the watermark (Section~\ref{sec:findings-adjudicating-the-trace}). A positive result indicates likely Claude involvement but leaves open whether Claude drafted the text or heavily edited a human draft~\cite{wm_anthropic2026_watermark}.
Before finalizing a judgment, the evaluator should share with the writer the detection report for the version under review and identify the rule being applied.
If the evaluator concludes that Claude drafted the text, they should identify the evidence for that conclusion. Sharing the existing report lets the writer inspect the evidence the evaluator actually used, even when the writer has no independent access to the detector.

\paragraph{Consider the writer's disclosure alongside their objection.}
\textsf{P28} disclosed using Claude for proofreading to explain why they objected to receiving the same watermark as writers who published unedited model output (Section~\ref{sec:findings-moralizing-the-trace}). The evaluator should read the objection alongside the writer's disclosure and address the reason the writer gives. An objection, on its own, is insufficient grounds for concluding that the writer concealed AI use. If the evaluator believes the disclosure was incomplete, they should identify what the rule required the writer to disclose and what the writer omitted. Any request for additional material should focus on that omission.

\paragraph{Let someone with authority reconsider the decision.}
Participants distinguished verifying a watermark from deciding whether it justified institutional action (Section~\ref{sec:findings-adjudicating-the-trace}). A question about detection should reach someone able to verify the result (e.g., the detector provider). A challenge to how the result was used should reach someone authorized to revise the institution's decision (e.g., an editor responsible for appeals). This reviewer should address the writer's specific objection and explain why they are upholding or revising the judgment under the applicable rule~\cite{wm_alfrink2023_contestable,wm_lyons2025_review_preferences}. Recording this decision separately from the detection report allows the institution to correct an unsupported authorship judgment while retaining a valid detection result.

\paragraph{What AI providers could change.}
AI providers could explain in each detection report what a positive result means. In Claude's case, Anthropic could state alongside each positive result that the detector cannot distinguish between a text Claude drafted and a human draft it heavily edited~\cite{wm_anthropic2026_watermark}. Writers and evaluators would then see that limitation when reading the report. Participants also questioned how writers could check a result about their own work (Section~\ref{sec:findings-adjudicating-the-trace}). If writers cannot run the detector themselves, the report could identify who can verify the result for the version under review and explain how to request that check. The check would cover only that version because testing successive drafts could reveal which edits cause the detector to miss the watermark~\cite{wm_kirchenbauer2023_watermark,wm_pang2024_no_free_lunch}.

Prior HCI work has developed tools that help writers document and disclose how they used AI~\cite{wm_hoque2024_hallmark,wm_ahmetoglu2026_daisy}. Our findings suggest that provenance tools should also help writers see how evidence of AI assistance was used to judge their work, and help them challenge a judgment that the evidence does not support.

\subsection{Limitations, Scope, and Transferability}
\label{sec:discussion-limitations}

We examined a single controversy involving one AI provider. Our analysis covers ten days of English-language posts from X alone (August 10--19, 2026, UTC), with a purposive sample for the qualitative analysis. Anthropic's proposed text watermark for Claude also drew discussion on other platforms, including Reddit and Hacker News~\cite{wm_forbes2026_backlash,wm_hackernews2026_watermark}. The search and relevance screening may have missed relevant posts, and clustering guided which conversations and issues received close qualitative attention.

The posts show how participants justified and challenged judgments in public. Discussion on X has a performative dimension~\cite{wm_marwick2011_imagined_audience}. Accounts of writing processes, detection tests, and institutional responses reflect what participants reported or anticipated. The counts describe policy positions in the analyzed sample. How common those positions were beyond the sample, whether views changed over time, and how institutions would decide actual cases remain open questions.

Whether the four interpretive practices (Sections~\ref{sec:findings-bounding-the-trace}--\ref{sec:findings-adjudicating-the-trace}) recur with other providers' text watermarks, with other provenance signals, or on other platforms remains open. The practices took shape under conditions that can differ across provenance systems.
\textit{Bounding the Trace} may recur where a signal indicates likely model involvement and leaves open how the model contributed. A test for an embedded signal can leave the same question open~\cite{wm_kirchenbauer2023_watermark}.
By contrast, HaLLMark records writers' interactions with an LLM and links them to passages in the text~\cite{wm_hoque2024_hallmark}.
\textit{Reconstructing Contribution} may persist where people disagree about which contributions count as writing. This more detailed record could clarify the division of work while leaving that question open.
In \textit{Moralizing the Trace}, some supporters treated accepting a provider-applied watermark as a sign of honesty.
In a study of social media labels, some participants interpreted platform flagging as a possible sign of concealment~\cite{wm_jung2025_generated_modified}. Whether the source of a label also shapes how audiences respond to writers' objections remains to be tested.
\textit{Adjudicating the Trace} may recur where writers rely on others to verify the results used to evaluate their work.
Public verification could let writers check for a watermark themselves~\cite{wm_kirchenbauer2023_watermark}. Who can act on the result would still depend on the rules and roles in that setting.

Our empirical claims about the four practices are limited to this controversy.
The conditions for writers' agency in Section~\ref{sec:discussion-agency} and the recommendations in Section~\ref{sec:discussion-implications} are proposals that remain to be evaluated in practice.
Future studies could follow writers through formal review to examine which records evaluators request, how they respond to writers' reasons, and who can revise a judgment.
\section{Conclusion}

The controversy over Claude's proposed text watermark turned on how evidence of AI involvement should inform judgments about a writer's contribution and honesty. Participants assessed what a detection result could establish, reconstructed who contributed what, debated what a writer's response to the watermark suggested about honesty, and disputed who could verify the watermark and who had the authority to act on a detection result.
Each of these four interpretive practices could support different responses, including calls to retain the goal of transparency while changing how the policy would work.
Writers' accounts of dictation, drafting, and editing gave participants grounds to argue about authorship while leaving open which contributions should count as writing. For some supporters, accepting the watermark was a sign of honesty about AI use. These supporters could read an objection as concealment even when the writer had disclosed how they used Claude.

We argue that writers' agency in AI-assisted writing extends beyond control over composition to their ability to challenge how others evaluate their work. A writer can have the final say over a text and still have little say in how it is judged. Under the proposal, the company that supplied the writing tool would also apply the watermark and decide who could verify it.
Article 50(2) of the EU AI Act requires providers to mark certain AI-generated or manipulated text in a machine-readable format~\cite{wm_eu2024_ai_act}.
As providers implement this requirement, restricted detector access may leave writers dependent on others to verify the detection results used to judge their work.

We propose three conditions for writers' agency in evaluation and offer corresponding recommendations for institutions that use watermark evidence to assess writers' work. AI providers could support these recommendations by explaining in each detection report what a positive result can establish and how the writer can request verification. These proposals draw on public arguments about one proposed watermark and remain to be evaluated in formal review. For HCI, our case suggests that provenance systems should support both transparency about AI involvement and writers' say in how their work is judged.

\section*{Ethics, Positionality, and Competing Interests}

This study received ethical approval from the Humanities and Social Sciences Ethics Committee at Swansea University, UK (Research Ethics Approval No.~1 2026 16755 17367).

The first author worked in China's technology industry for several years before beginning doctoral studies in the United States. The second author is based in the United Kingdom and has worked exclusively in academia. As academic writers, we recognize that our understanding of what constitutes authorship may be shaped by disciplinary conventions regarding writing and editorial assistance. We therefore sought to remain attentive to how participants themselves distinguished editing from writing and justified their judgments about authorship credit, rather than treating our own assumptions as universal.

This study received no funding. Neither author has any past or present employment or financial ties to Anthropic. Although the first author previously worked for companies involved in the development or commercial application of large language models, she has no ongoing financial ties to these companies. Neither Anthropic nor these former employers had any role in this study.

\section*{AI Disclosure}
The teaser figure (Figure~\ref{fig:teaser}) was generated using GPT-6 Astra (OpenAI). Figure~\ref{fig:wm-corpus-flow} was created by the authors in Figma.

\begin{acks}
The authors wish to thank the anonymous reviewers and associate chairs for their careful reading and thoughtful suggestions, which substantially improved the quality of this paper.
\end{acks}

\bibliographystyle{ACM-Reference-Format}
\bibliography{reference}

\clearpage

\appendix
\raggedbottom

\section{Supplementary Methods}
\label{app:wm-methods}

\subsection{Collection Procedure and Dataset Composition}
\label{app:wm-collection}

We used TwitterAPI.io advanced search~\cite{wm_twitterapiio} with the query ``Claude watermark'' for the period from August 10, 2026 at 00:00:00 UTC to August 19, 2026 at 22:45:26 UTC.
We ran three versions of the query: one using the search phrase alone, one adding \texttt{filter:nativeretweets} for native reposts, and one adding \texttt{filter:images} for posts containing images.
No language filter was imposed.
The English-language restriction was applied later, during relevance screening (Section~\ref{sec:data-collection}).
Each query initially covered 239 one-hour windows, with the final window ending at the specified cutoff.

The API returns at most 20 posts per page.
We requested the first page of each window twice.
If both responses contained fewer than 20 posts but returned different sets of post IDs, we requested the first page a third time.
A window was treated as saturated if any response returned at least 20 posts or if the combined responses contained at least 20 distinct post IDs.
Saturated windows longer than 60 seconds were divided in half, and the procedure was repeated for each half.
Collection checks showed that the API's \texttt{has\_\allowbreak{}next\_\allowbreak{}page} flag was unreliable, so we used the criteria above to decide which windows to subdivide.
Across the three queries, the procedure made 2,578 search requests and produced 989 final windows.
None of the final windows met the saturation criterion, although this does not establish complete coverage of matching posts on X.

The initial search returned 6,016 distinct seed posts.
We then collected linked replies and quote posts using the same date range and retained source posts embedded in quote or repost records.
Some of the embedded quote sources predated the search window.
Of these earlier posts, 33 were included in clustering and one in the final analytic corpus.
We deduplicated records by post ID and retained information on how each post was collected, such as through search or reply expansion.
The resulting dataset contained 56,329 distinct post IDs.

The API endpoint for listing reposting accounts returned no records in this collection.
We therefore constructed native-repost relations from the timestamped repost records returned by the native-repost search.
The dataset also included 4,193 indexed media objects.
We analyzed post text and relational information. Attached media such as images and videos were excluded from the analysis (Section~\ref{sec:data-collection}).
Table~\ref{tab:wm-corpus-accounting} summarizes the collected data, the sets used at each stage of analysis, and the parent--reply subset.

\begin{table*}[htbp]
\centering
\small
\caption{Collected Data and Analytic Sets}
\label{tab:wm-corpus-accounting}
\begin{tabular}{@{}>{\raggedright\arraybackslash}p{0.457\textwidth}r>{\raggedright\arraybackslash}p{0.457\textwidth}@{}}
\toprule
\textbf{Object or set} & \textbf{Count} & \textbf{Use or description} \\
\midrule
{}Seed posts returned by search & 6,016 & Starting points for collecting replies and quote posts \\
Distinct post IDs after expansion & 56,329 & Collected dataset \\
Collected reply relations & 48,717 & Links from parent posts to replies \\
Collected quote relations & 3,121 & Links from quoted posts to quote posts \\
Collected native-repost relations & 2,513 & Links between source posts and reposting accounts \\
Indexed media objects & 4,193 & Collected but not analyzed \\
Non-empty posts labeled as English by the API & 47,461 & Posts submitted to relevance screening \\
Posts classified relevant & 21,313 & Input to clustering and the sampling pool for qualitative analysis \\
Posts classified non-relevant & 26,148 & Excluded by the relevance classifier \\
Purposively selected posts & 1,549 & Posts included in contextual reading and structured coding \\
Posts retained after scope coding & 1,537 & Final analytic corpus for qualitative interpretation and descriptive summaries \\
Posts with a coded relational target & 1,369 & Posts coded as addressing a parent post, a quoted post, or both \\
Posts in the parent--reply subset & 1,092 & Distinct posts in eligible parent--reply pairs \\
Parent--reply pairs & 1,007 & Distinct pairs in which both posts were in the final analytic corpus and the reply's coded target included the parent \\
\bottomrule
\end{tabular}
\begin{flushleft}
\textit{Note.} Post sets overlap or are nested. Relation counts and media counts refer to different objects and should not be added to post counts. Within the final analytic corpus, the 1,369 posts with a coded relational target have REL\_\allowbreak{}target\_\allowbreak{}type equal to parent, quoted, or both.

\end{flushleft}
\end{table*}

\subsection{Relevance Screening and Model Selection}
\label{app:wm-screening}

From the collected dataset, we screened the 47,461 non-empty posts that the API labeled as English (\texttt{en}).
We set the reference sample size at 475 posts by rounding up 1\% of the full screening population.
Of the 400 posts seen in a preliminary coding exercise, 280 belonged to this population and were excluded from the sampling frame, leaving 47,181 eligible posts.
We drew a simple random sample without replacement, with no additional restriction on post length.
A fixed random-number seed (20260824) made the draw reproducible.
Two coders labeled the sampled posts independently, with machine-generated labels and scores hidden.
Section~\ref{sec:data-collection} reports coder agreement and how disagreements were resolved. The final reference set contained 215 relevant and 260 non-relevant posts.
Panels A and C of Table~\ref{tab:wm-screening-codebook} provide the rules and examples.

We chose an embedding-based classifier to keep screening costs within the project budget.
Once the embeddings were available, classifier training and prediction ran locally without further API calls.
Generative LLM classifiers, including GPT models, were not included in the comparison.

Each post was represented by a 3,072-dimensional\hspace{0pt plus 4em}\allowbreak\space \texttt{text-embedding-3-large} vector~\cite{wm_openai_embeddings} and 12 structural features describing post type, available context, and text length.
The embedding input combined separately marked sections for the current post and any available parent, quoted-post, and linked-article text.
Structural features included three post-type indicators (native repost, reply, and quote) and three context indicators (the presence of parent, quoted-post, and linked-article text).
Four length features measured the current post's character and word counts, the combined context's character count, and the total character count of the post and context. Each count was transformed using \(\log(1 + x)\).
Two further indicators recorded whether the current post's text began with \texttt{RT @} and whether it contained four words or fewer.

The 475 reference posts belonged to 250 conversations.
We compared six classifier families in scikit-learn~\cite{wm_pedregosa2011} using nested, stratified, conversation-grouped cross-validation.
We used five outer folds to estimate performance on held-out conversations and four inner folds within each outer training set to select hyperparameters.
Each conversation remained intact at both levels.
Models were ranked by pooled out-of-fold \textit{F1}, with \textit{ROC-AUC} and average precision as secondary diagnostics.

The support vector machine with a radial basis function kernel (RBF SVM~\cite{wm_cortes1995}) had the highest pooled out-of-fold \textit{F1} (.899) and was selected for screening (Table~\ref{tab:wm-screening-codebook}, Panel B).
Its pooled out-of-fold accuracy was .909.
The final model used \(C = 3\), \(\gamma = .3\), balanced class weights, and a decision threshold of zero.
Structural features were standardized and weighted at 0.3, while the embedding vector received weight 1.0.
We refit the model on all 475 posts using their final reference labels. It classified 21,313 of the 47,461 screened posts as relevant.
The cross-validation results on held-out conversations supported using the classifier to screen this corpus for exploratory clustering and purposive sampling.

False negatives could exclude relevant posts from clustering and from the sampling pool for qualitative analysis, while false positives could introduce irrelevant material.
Subsequent scope coding removed out-of-scope posts from the qualitative sample.
Posts excluded by the classifier remained outside the formal sampling pool, although some of their text was available as context (Appendix~\ref{app:wm-sampling}).

\aptLtoX{\begin{table*}[htbp]
\centering
\small
\caption{Relevance-Screening Codebook and Classifier Comparison}
\label{tab:wm-screening-codebook}

\begin{tabular}{@{}>{\raggedright\arraybackslash}p{0.19\textwidth}>{\raggedright\arraybackslash}p{0.790\textwidth}@{}}
\multicolumn{2}{@{}l}{\textbf{Panel A. Relevance-screening codebook}} \\
\hline
\textbf{Decision or rule} & \textbf{Operational criterion} \\
\hline
Relevant (1) & The current post makes an interpretable contribution concerning Claude or Anthropic text watermarking, AI involvement in writing, disclosure, detection, authorship, or related social and institutional consequences. \\
\addlinespace[3pt]
Not relevant (0) & The current post does not meet the relevance criterion or falls under one of the exclusions below. \\
\addlinespace[3pt]
Topic exclusions & Off-topic discussion; general AI discussion without a connection to writing or source attribution; watermarks on non-text media. \\
\addlinespace[3pt]
Contribution exclusions & Low-information reactions; posts whose relevance comes only from contextual material; link-only posts; promotion; and native reposts without added authored text. \\
\addlinespace[3pt]
Context boundary & Parent, quoted, or linked-article text may clarify what the current post refers to. Relevance cannot be assigned solely because that contextual material is relevant. \\
\addlinespace[3pt]
Decision unit & Code the current post's contribution. Do not assign claims from parent or quoted posts to the current author. \\
\hline
\end{tabular}

\begin{tabular}{@{}>{\raggedright\arraybackslash}p{0.631\textwidth}rrrrl@{}}
\multicolumn{6}{@{}l}{\textbf{Panel B. Classifier comparison}} \\
\hline
\textbf{Classifier pipeline} & \textbf{\textit{Precision}} & \textbf{\textit{Recall}} & \textbf{\textit{F1}} & \textbf{\textit{ROC-AUC}} & \textbf{Selection} \\
\hline
{}RBF SVM & .910 & .888 & .899 & .961 & Selected \\
Linear SVM & .889 & .893 & .891 & .961 & -- \\
Logistic regression & .881 & .898 & .889 & .959 & -- \\
Extra Trees & .927 & .828 & .875 & .951 & -- \\
PCA + histogram gradient boosting & .869 & .865 & .867 & .939 & -- \\
Multilayer perceptron & .856 & .860 & .858 & .926 & -- \\
\hline
\end{tabular}

\begin{tabular}{@{}>{\raggedright\arraybackslash}p{0.46\textwidth}>{\raggedright\arraybackslash}p{0.14\textwidth}>{\raggedright\arraybackslash}p{0.360\textwidth}@{}}
\multicolumn{3}{@{}l}{\textbf{Panel C. Examples of human relevance decisions}} \\
\hline
\textbf{Original excerpt and necessary context} & \textbf{Final reference label} & \textbf{Reason for the decision} \\
\hline
\textbf{Current post:} ``\textit{LLMs generate text based on statistical patterns. You can affect how the data is generated, so you will be able to detect if the text came out of an LLM or not.}'' & Relevant (1) & The post offers an interpretable explanation of AI-text detection. \\
\addlinespace[3pt]
\textbf{Parent post:} ``\textit{from a software engineering perspective, it is design docs and agent messages which can explain technical concepts concisely, without jargon, adapted to the reader, using terminology shared across the codebase}''\par \textbf{Reply:} ``\textit{this is great and idt even the frontier can do this for me rn} [loudly crying face emoji] \textit{wb outside of code?}'' & Relevant (1) & The reply adds a substantive question about AI-assisted writing. The parent clarifies what the question refers to. \\
\addlinespace[3pt]
\textbf{Parent post:} ``\textit{Watermarking without quality loss is a bit unintuitive, doesn't feel like it should work. I made this artifact with Claude to help me understand how it works, sharing in case it's helpful.}''\par \textbf{Reply:} ``\textit{Thanks I hate it}'' & Not relevant (0) & The reply is a low-information reaction. The parent's discussion of watermarking does not, by itself, make the reply relevant. \\
\addlinespace[3pt]
\textbf{Native repost:} ``\textit{RT} [handle omitted]: \textit{An AI-watermark remover tool to remove AI provenance marks from Claude, Gemini, and OpenAI.}\par \textit{Watermarks-remover strips\ldots{}}'' & Not relevant (0) & Although the shared material concerns watermarking, the native repost contains no added authored contribution. \\
\hline
\end{tabular}
\begin{flushleft}
\textit{Note.} Relevance decisions apply to the current post's contribution; parent posts are provided as context. Panel B treats relevant as the positive class and reports metrics calculated from pooled outer-fold predictions. Panel C presents excerpts and final labels from the 475-post human reference set, with account mentions and URLs omitted. The second example was resolved as relevant through adjudication. The native-repost excerpt was already truncated in the stored text. RBF = radial basis function; SVM = support vector machine; PCA = principal component analysis.

\end{flushleft}
\end{table*}}{\begin{table*}[htbp]
\centering
\small
\caption{Relevance-Screening Codebook and Classifier Comparison}
\label{tab:wm-screening-codebook}
{\raggedright\textbf{Panel A. Relevance-screening codebook}\par}
\smallskip
\begin{tabular}{@{}>{\raggedright\arraybackslash}p{0.19\textwidth}>{\raggedright\arraybackslash}p{0.790\textwidth}@{}}
\toprule
\textbf{Decision or rule} & \textbf{Operational criterion} \\
\midrule
Relevant (1) & The current post makes an interpretable contribution concerning Claude or Anthropic text watermarking, AI involvement in writing, disclosure, detection, authorship, or related social and institutional consequences. \\
\addlinespace[3pt]
Not relevant (0) & The current post does not meet the relevance criterion or falls under one of the exclusions below. \\
\addlinespace[3pt]
Topic exclusions & Off-topic discussion; general AI discussion without a connection to writing or source attribution; watermarks on non-text media. \\
\addlinespace[3pt]
Contribution exclusions & Low-information reactions; posts whose relevance comes only from contextual material; link-only posts; promotion; and native reposts without added authored text. \\
\addlinespace[3pt]
Context boundary & Parent, quoted, or linked-article text may clarify what the current post refers to. Relevance cannot be assigned solely because that contextual material is relevant. \\
\addlinespace[3pt]
Decision unit & Code the current post's contribution. Do not assign claims from parent or quoted posts to the current author. \\
\bottomrule
\end{tabular}
\par\medskip
{\raggedright\textbf{Panel B. Classifier comparison}\par}
\smallskip
\begin{tabular}{@{}>{\raggedright\arraybackslash}p{0.631\textwidth}rrrrl@{}}
\toprule
\textbf{Classifier pipeline} & \textbf{\textit{Precision}} & \textbf{\textit{Recall}} & \textbf{\textit{F1}} & \textbf{\textit{ROC-AUC}} & \textbf{Selection} \\
\midrule
{}RBF SVM & .910 & .888 & .899 & .961 & Selected \\
Linear SVM & .889 & .893 & .891 & .961 & -- \\
Logistic regression & .881 & .898 & .889 & .959 & -- \\
Extra Trees & .927 & .828 & .875 & .951 & -- \\
PCA + histogram gradient boosting & .869 & .865 & .867 & .939 & -- \\
Multilayer perceptron & .856 & .860 & .858 & .926 & -- \\
\bottomrule
\end{tabular}
\par\medskip
{\raggedright\textbf{Panel C. Examples of human relevance decisions}\par}
\smallskip
\begin{tabular}{@{}>{\raggedright\arraybackslash}p{0.46\textwidth}>{\raggedright\arraybackslash}p{0.14\textwidth}>{\raggedright\arraybackslash}p{0.360\textwidth}@{}}
\toprule
\textbf{Original excerpt and necessary context} & \textbf{Final reference label} & \textbf{Reason for the decision} \\
\midrule
\textbf{Current post:} ``\textit{LLMs generate text based on statistical patterns. You can affect how the data is generated, so you will be able to detect if the text came out of an LLM or not.}'' & Relevant (1) & The post offers an interpretable explanation of AI-text detection. \\
\addlinespace[3pt]
\textbf{Parent post:} ``\textit{from a software engineering perspective, it is design docs and agent messages which can explain technical concepts concisely, without jargon, adapted to the reader, using terminology shared across the codebase}''\par \textbf{Reply:} ``\textit{this is great and idt even the frontier can do this for me rn} [loudly crying face emoji] \textit{wb outside of code?}'' & Relevant (1) & The reply adds a substantive question about AI-assisted writing. The parent clarifies what the question refers to. \\
\addlinespace[3pt]
\textbf{Parent post:} ``\textit{Watermarking without quality loss is a bit unintuitive, doesn't feel like it should work. I made this artifact with Claude to help me understand how it works, sharing in case it's helpful.}''\par \textbf{Reply:} ``\textit{Thanks I hate it}'' & Not relevant (0) & The reply is a low-information reaction. The parent's discussion of watermarking does not, by itself, make the reply relevant. \\
\addlinespace[3pt]
\textbf{Native repost:} ``\textit{RT} [handle omitted]: \textit{An AI-watermark remover tool to remove AI provenance marks from Claude, Gemini, and OpenAI.}\par \textit{Watermarks-remover strips\ldots{}}'' & Not relevant (0) & Although the shared material concerns watermarking, the native repost contains no added authored contribution. \\
\bottomrule
\end{tabular}
\begin{flushleft}
\textit{Note.} Relevance decisions apply to the current post's contribution; parent posts are provided as context. Panel B treats relevant as the positive class and reports metrics calculated from pooled outer-fold predictions. Panel C presents excerpts and final labels from the 475-post human reference set, with account mentions and URLs omitted. The second example was resolved as relevant through adjudication. The native-repost excerpt was already truncated in the stored text. RBF = radial basis function; SVM = support vector machine; PCA = principal component analysis.

\end{flushleft}
\end{table*}}

\subsection{Clustering and Computational Diagnostics}
\label{app:wm-clustering}

We L2-normalized the contextual embeddings for the 21,313 posts classified as relevant, reduced them to 64 components using randomized principal component analysis (PCA), and L2-normalized the reduced vectors.
The components retained 63.5\% of embedding variance.
Each post's fitting weight was inversely proportional to the number of retained posts in its conversation, giving every conversation equal total weight in MiniBatchKMeans fitting~\cite{wm_pedregosa2011,wm_sculley2010}.
Table~\ref{tab:wm-cluster-settings} reports the candidate cluster counts and model settings.

We compared candidate solutions using cosine silhouette~\cite{wm_rousseeuw1987} to assess separation and the adjusted Rand index (\textit{ARI})~\cite{wm_hubert1985} to assess agreement between two clustering runs with different random seeds (the primary and comparison runs).
Both diagnostics used the same sample of 2,000 posts from 2,000 different conversations.
We ranked the candidate solutions from highest to lowest on each diagnostic and summed the two ranks for each solution.
The 21-cluster solution had the lowest rank sum, with \textit{silhouette} = .167 and \textit{ARI} = .577 on this sample.
For the selected solution, \textit{ARI} across all 21,313 posts was .385.
We also inspected cluster sizes and the number of conversations represented in each cluster.

We profiled each cluster using distinctive single words and two-word phrases from current-post text, together with 12 representative posts.
To select representative posts and assess assignment confidence, we recalculated cluster centroids from the reduced vectors.
Each conversation contributed equal total weight within a cluster, and the resulting centroids were L2-normalized.
We ranked representative candidates by cosine similarity to these centroids and selected at most one post per conversation.
The first eight representatives also came from different authors.
These profiles informed descriptive cluster labels and the grouping of the 21 clusters into nine issue domains (Table~\ref{tab:cluster-map}).

Post-weighted domain shares count each post equally.
For conversation-balanced shares, each conversation contributes equal total weight, divided among domains according to the proportions of its retained posts assigned to each domain.
We separately report the number of conversations represented in each domain.
These counts overlap because a conversation can include posts in several domains.

We assigned heuristic confidence levels to cluster assignments based on agreement between runs, centroid agreement, and a similarity margin.
We matched cluster labels one-to-one between runs to maximize conversation-weighted overlap.
Each comparison-run cluster was mapped to the primary-run issue domain with which it had the greatest conversation-weighted overlap.
Centroid agreement meant that the assigned cluster's recalculated centroid had the highest cosine similarity to the post.
The margin was the cosine similarity to the assigned centroid minus the highest similarity to another centroid.
High confidence required stable cluster and issue-domain assignments across runs, centroid agreement, and a margin of at least .10.
Among the remaining posts, medium confidence required stable issue-domain assignment, centroid agreement, and a margin of at least .03.
All other assignments were low confidence.
These levels summarize computational assignment consistency and informed supplementary sampling (Appendix~\ref{app:wm-sampling}).

\begin{table*}[htbp]
\centering
\small
\caption{Clustering Settings and Model-Selection Diagnostics}
\label{tab:wm-cluster-settings}
\begin{tabular}{@{}>{\raggedright\arraybackslash}p{0.32\textwidth}>{\raggedright\arraybackslash}p{0.660\textwidth}@{}}
\toprule
\textbf{Setting} & \textbf{Value or procedure} \\
\midrule
Candidate cluster counts & \(k\) = 10, 12, 15, 18, 21, 24, 28, 32, 36 \\
Primary run: seed and initializations & 20260826; eight initializations \\
Comparison run: seed and initializations & 20260827; five initializations \\
Batch size & 2,048 \\
Maximum passes over the full dataset (\texttt{max\_\allowbreak{}iter}) & 250 \\
Maximum consecutive mini-batches without improvement (\texttt{max\_\allowbreak{}no\_\allowbreak{}improvement}) & 25 \\
Reassignment ratio & .01 \\
Separation diagnostic & Cosine silhouette on the 2,000-post diagnostic sample \\
Stability diagnostic & \textit{ARI} between runs on the same diagnostic sample; also calculated for all posts \\
Selection rule & Lowest sum of silhouette and diagnostic-sample \textit{ARI} ranks \\
Selected solution & 21 clusters; diagnostic-sample \textit{silhouette} = .167 and \textit{ARI} = .577; all-post \textit{ARI} = .385 \\
\bottomrule
\end{tabular}
\end{table*}

\subsection{Purposive Sampling}
\label{app:wm-sampling}

Starting from the 21,313 posts retained by relevance screening, we used dominant issue domains to select conversations and cluster assignments to sample supplementary posts.
When posts shared a \texttt{normalized\_\allowbreak{}text} value, we kept the one with the highest word count.
All word counts refer to the post's own text.
A conversation qualified for selection if it contained between 4 and 120 relevance-screened, deduplicated posts from at least three distinct authors and had a median post length of at least eight words.
A cap of 45 posts per conversation was applied only after the conversations were selected.

A conversation's dominant issue domain was the most frequent domain among its relevance-screened, deduplicated posts.
Within each domain, the ranking score was the product of the number of distinct authors, the natural logarithm of (1 + mean word count), and the number of issue domains represented.
For a domain quota \(q\), we randomly selected \(q\) conversations without replacement from a pool of up to the \(3q\) highest-ranked candidates.
Selection used a NumPy random generator with a fixed random-number seed (20260827) for reproducibility.
The seven quotas yielded 35 conversations (Table~\ref{tab:wm-thread-sampling}, Panel A).
T07 (humor and brief reactions) and T09 (adjacent and residual material) received no conversation quota because this component prioritized detailed discussion of substantive watermark issues.

For selected conversations with 45 or fewer relevance-screened, deduplicated posts, we included all of these posts.
For longer conversations, we retained the earliest non-reply posts (up to three) and filled the remaining places with the longest of the other posts.
We then ordered the selected posts chronologically.
The conversation sample comprised 1,275 posts, with 12--45 per conversation.

To broaden coverage beyond the selected exchanges, we sampled supplementary posts from other conversations, requiring at least 20 words in the post itself.
Quotas covered 20 clusters, including both T07 clusters (Table~\ref{tab:wm-thread-sampling}, Panel B).
Within each cluster, we reserved 40\% of the quota, rounded to the nearest integer and limited by availability, for posts with low-confidence cluster assignments (Appendix~\ref{app:wm-clustering}).
We drew the remaining posts from those with medium- or high-confidence assignments.
Within each confidence group, sampling was without replacement, with weights proportional to \(\sqrt{\min(w_i,300)}\), where \(w_i\) is the post's word count.
Weights increased with post length and stopped increasing above 300 words.
This step continued with the same random generator used for conversation selection.

The supplementary sample contained 274 posts (42 original posts, 31 quote posts without a reply relation, 191 replies without a quote, and 10 posts with both relations).
Combined with the conversation sample, this yielded 1,549 distinct posts.
Scope coding excluded 12, leaving 1,537 for analysis.

For manual coding, we read each sampled post in full alongside available text from the posts it replied to or quoted. The reading files showed up to the first 600 characters of each parent or quoted post.
Across the 1,549 sampled posts, 1,112 of the 1,411 available context excerpts (78.8\%) showed the source text in full. For the remaining 299 excerpts, the median length shown was about 100 words.
The context included text from some posts excluded during relevance screening and from others left out by the 45-post cap.
We coded a contextual post separately only if it was also in the sample.
We recorded unclear references and unclear reply relations in coding notes and confidence ratings.
For example, one reply received a LOW confidence rating because an unresolved reference in its parent made it unclear whether the reply agreed or disagreed.

\aptLtoX{\begin{table*}[htbp]
\centering
\small
\caption{Qualitative Sampling Allocations}
\label{tab:wm-thread-sampling}
\begin{tabular}{@{}>{\raggedright\arraybackslash}p{0.752\textwidth}rr@{}}
\multicolumn{3}{@{}l}{\textbf{Panel A. Conversation quotas and retained posts}} \\
\hline
\textbf{Dominant issue domain} & \textbf{Conversations} & \textbf{Retained posts} \\
\hline
T01: Rollout and factual reporting & 2 & 90 \\
T02: Mechanism, detection, and output quality & 6 & 207 \\
T03: Robustness, evasion, and removal & 6 & 270 \\
T04: EU governance and extraterritoriality & 7 & 275 \\
T05: Authorship, editing, and co-creation & 7 & 300 \\
T06: Market backlash and model switching & 4 & 60 \\
T08: Industry and professional implications & 3 & 73 \\
\hline
Total & 35 & 1,275 \\
\hline
\end{tabular}
\begin{tabular}{@{}l>{\raggedright\arraybackslash}p{0.828\textwidth}r@{}}
\multicolumn{3}{@{}l}{\textbf{Panel B. Supplementary post quotas}} \\
\hline
\textbf{Issue domain} & \textbf{Cluster quotas} & \textbf{Total} \\
\hline
{}T01 & S01.1: 6; S01.2: 6; S01.3: 4; S01.4: 4 & 20 \\
T02 & S02.1: 22; S02.2: 16; S02.3: 8 & 46 \\
T03 & S03.1: 16; S03.2: 24 & 40 \\
T04 & S04.1: 22; S04.2: 30 & 52 \\
T05 & S05.1: 14; S05.2: 22; S05.3: 6; S05.4: 24 & 66 \\
T06 & S06.1: 12; S06.2: 14 & 26 \\
T07 & S07.1: 4; S07.2: 4 & 8 \\
T08 & S08.1: 16 & 16 \\
\hline
{}Total & -- & 274 \\
\hline
\end{tabular}
\begin{flushleft}
\textit{Note.} Conversation quotas were applied to each conversation's dominant issue domain. Individual posts could concern other domains. Supplementary quotas were applied to post-level cluster assignments. Domain and cluster codes correspond to Tables~\ref{tab:wm-topic-examples-v2} and~\ref{tab:cluster-map}.
\end{flushleft}
\end{table*}}{\begin{table*}[htbp]
\centering
\small
\caption{Qualitative Sampling Allocations}
\label{tab:wm-thread-sampling}
{\raggedright\textbf{Panel A. Conversation quotas and retained posts}\par}
\smallskip
\begin{tabular}{@{}>{\raggedright\arraybackslash}p{0.752\textwidth}rr@{}}
\toprule
\textbf{Dominant issue domain} & \textbf{Conversations} & \textbf{Retained posts} \\
\midrule
T01: Rollout and factual reporting & 2 & 90 \\
T02: Mechanism, detection, and output quality & 6 & 207 \\
T03: Robustness, evasion, and removal & 6 & 270 \\
T04: EU governance and extraterritoriality & 7 & 275 \\
T05: Authorship, editing, and co-creation & 7 & 300 \\
T06: Market backlash and model switching & 4 & 60 \\
T08: Industry and professional implications & 3 & 73 \\
\midrule
Total & 35 & 1,275 \\
\bottomrule
\end{tabular}
\par\medskip
{\raggedright\textbf{Panel B. Supplementary post quotas}\par}
\smallskip
\begin{tabular}{@{}l>{\raggedright\arraybackslash}p{0.828\textwidth}r@{}}
\toprule
\textbf{Issue domain} & \textbf{Cluster quotas} & \textbf{Total} \\
\midrule
{}T01 & S01.1: 6; S01.2: 6; S01.3: 4; S01.4: 4 & 20 \\
T02 & S02.1: 22; S02.2: 16; S02.3: 8 & 46 \\
T03 & S03.1: 16; S03.2: 24 & 40 \\
T04 & S04.1: 22; S04.2: 30 & 52 \\
T05 & S05.1: 14; S05.2: 22; S05.3: 6; S05.4: 24 & 66 \\
T06 & S06.1: 12; S06.2: 14 & 26 \\
T07 & S07.1: 4; S07.2: 4 & 8 \\
T08 & S08.1: 16 & 16 \\
\midrule
{}Total & -- & 274 \\
\bottomrule
\end{tabular}
\begin{flushleft}
\textit{Note.} Conversation quotas were applied to each conversation's dominant issue domain. Individual posts could concern other domains. Supplementary quotas were applied to post-level cluster assignments. Domain and cluster codes correspond to Tables~\ref{tab:wm-topic-examples-v2} and~\ref{tab:cluster-map}.
\end{flushleft}
\end{table*}}

\subsection{Structured Codebook and Reliability}
\label{app:wm-coding}

We manually coded the 1,549 posts selected through purposive sampling.
The final codebook contained 93 fields (74 substantive binary codes, 13 categorical fields including coder confidence, four derived NONE checks, and two metadata fields).
It was frozen before the held-out reliability test.
Table~\ref{tab:wm-human-codebook} summarizes the field definitions and coding rules.
It also specifies how detailed reply relations were mapped to five macro-categories and interactional moves to seven macro-categories for structured comparisons.

Coders first assessed the current post's scope, content focus, policy position, and substantive claims.
They then used available parent and quoted text to identify what the post addressed and how it responded.
Finally, they recorded negotiated distinctions, process flags, coding confidence, and notes.
Claims and positions from contextual material were not assigned to the current post.
Machine cluster labels and assignment-confidence scores were omitted from structured coding files.

The coding sample comprised 200 double-coded and adjudicated pilot posts, 150 held-out posts, and 1,199 remain\-ing posts.
Both coders independently coded the held-out set.
The remaining 1,199 posts were single-coded in two nonoverlapping sets of 600 and 599, one per coder.

The held-out set was a stratified random sample, with strata defined by sampling component (conversation sample or supplementary sample) and parent-context availability.
We calculated reliability before adjudication using raw agreement, nominal Krippendorff's \textit{alpha}~\cite{wm_krippendorff2018}, and Gwet's \textit{AC1}~\cite{wm_gwet2008}, with \textit{AC1} as the primary statistic for imbalanced and sparse fields~\cite{wm_gwet2008,wm_krippendorff2018}.
Table~\ref{tab:wm-reliability} reports these statistics for the 13 categorical fields. The table note summarizes reliability for the macro-categories and substantive binary codes.
Held-out disagreements on selected fields were then adjudicated through discussion, as in the pilot, and reliability was not recomputed from adjudicated labels.

\begin{table*}[htbp]
\centering
\small
\caption{Structured Codebook}\label{tab:wm-human-codebook}
\begin{tabular}{@{}>{\raggedright\arraybackslash}p{0.29\textwidth}>{\raggedright\arraybackslash}p{0.686\textwidth}@{}}
\toprule
\textbf{Field or code} & \textbf{Categories and coding criteria} \\
\midrule
\multicolumn{2}{@{}l}{\textbf{Categorical fields (13, including coder confidence)}}\\[3pt]
\texttt{ANALYTIC\_\allowbreak SCOPE} & \texttt{IN}: substantive discussion of watermarking, provenance, authorship, governance, evasion, or market responses; \texttt{ADJACENT}: broader AI issues that explain the conversation; \texttt{OUT}: unrelated or unusable material. In-thread hostile interaction remains in scope.\\
\addlinespace[3pt]
\texttt{CONT\_primary}; \texttt{CONT\_secondary} & Dominant content focus, with a secondary focus only when necessary: CT1 trace meaning; CT2 mechanism and quality; CT3 authorship and ownership; CT4 governance and authority; CT5 harm distribution; CT6 responsibility and blame; CT7 responses and markets; CT8 meta-debate; CT9 neutral reporting or other relevant content. The primary focus follows the main object of evaluation or action; secondary may be \texttt{NONE}.\\
\addlinespace[3pt]
\texttt{POS\_current\_\allowbreak policy} & P0 neutral or unclear; P1 accept the current arrangement; P2 support the transparency/provenance goal while seeking implementation changes; P3 oppose the arrangement; P4 mixed or conditional. Factual correction and unevaluated predictions do not alone establish acceptance or opposition.\\
\addlinespace[3pt]
\texttt{POS\_transparency\_\allowbreak goal} & \texttt{SUPPORT}, \texttt{OPPOSE}, \texttt{MIXED}, or \texttt{NOT\_STATED}. Requires explicit evaluation of the transparency/disclosure goal in the focal text; neither a repair proposal nor personal disclosure practice automatically establishes goal support.\\
\addlinespace[3pt]
\texttt{RESP\_primary} & Strongest attribution of responsibility or agency: \texttt{EU}, \texttt{ANTHROPIC}, \texttt{BOTH} (EU and Anthropic equally), \texttt{DOWNSTREAM}, \texttt{USER}, \texttt{STRUCTURAL}, \texttt{INDUSTRY}, or \texttt{UNCLEAR\_NONE}. All explicitly attributed actors may also receive binary responsibility codes.\\
\addlinespace[3pt]
\texttt{EXIT\_watermark\_\allowbreak role} & For self-directed exit (ACT07/08): \texttt{PRIMARY}, \texttt{CONTRIBUTORY}, \texttt{SYMBOLIC\_LAST\_STRAW}, or \texttt{UNMENTIONED}. Watermark causation must appear in the focal text; thread context alone does not establish it. Otherwise \texttt{NA}.\\
\addlinespace[3pt]
\texttt{EXIT\_destination} & \texttt{COMPETITOR}: another commercial provider; \texttt{OPEN\_LOCAL}: open, local, or self-hosted models; \texttt{NO\_AI}: cessation of AI use; \texttt{UNSPECIFIED}: destination unstated; \texttt{NA}: no exit.\\
\addlinespace[3pt]
\texttt{REL\_target\_type} & \texttt{parent}, \texttt{quoted}, \texttt{both}, or \texttt{none}. When both contexts exist, \texttt{both} requires explicit engagement with both; otherwise use the clearly addressed quotation or default to the parent.\\
\addlinespace[3pt]
\texttt{REL\_parent\_reply} & REL01 agree and repeat; REL02 agree and extend with evidence, consequences, or action; REL03 agree with qualification; REL04 dispute a fact; REL05 dispute a value, attribution, or policy inference; REL06 reframe; REL07 answer or clarify; REL08 counterexample; REL09 topic shift; REL10 unclear relation; REL11 evaluate an event reported by a neutral parent; \texttt{REL\_NA}: no target. Relation direction concerns the target's claim, independently of policy position.\\
\addlinespace[3pt]
\texttt{IM\_primary}; \texttt{IM\_secondary} & Main interactional move, with a secondary move only when necessary: IM01 report/explain; IM02 ask/clarify; IM03 agree/endorse; IM04 elaborate/corroborate; IM05 correct a fact; IM06 challenge/rebut; IM07 qualify/concede; IM08 distinguish/narrow; IM09 reframe/shift; IM10 propose repair; IM11 practical action, including collective mobilization; IM12 moralize/delegitimize; IM13 humor/mockery; IM14 self-correct/update; IM15 meta-comment; IM16 other/unclear. Secondary may be \texttt{NONE}.\\
\addlinespace[3pt]
\texttt{CODER\_CONFIDENCE} & \texttt{HIGH}: direct evidence; \texttt{MEDIUM}: interpretable ambiguity, irony, or overlapping boundaries; \texttt{LOW}: competing interpretations or missing context, requiring a note. Used for audit.\\[5pt]
\multicolumn{2}{@{}l}{\textbf{Responsibility (6 binary codes)}}\\[3pt]
\texttt{RESP\_EU} & Explicitly attributes responsibility, obligation, or agency to EU institutions or regulators.\\
\texttt{RESP\_ANTHROPIC} & Explicitly attributes responsibility, obligation, or agency to Anthropic.\\
\texttt{RESP\_DOWNSTREAM} & Attributes responsibility to schools, courts, employers, platforms, or detection services.\\
\texttt{RESP\_USER} & Attributes responsibility or agency to users, including nondisclosure or removal.\\
\texttt{RESP\_STRUCTURAL} & Explains responsibility through engineering costs, regulatory spillover, or market structures.\\
\texttt{RESP\_INDUSTRY} & Attributes responsibility to multiple providers or the industry collectively. A single other provider receives \texttt{INDUSTRY} in the primary field, a provider note, and 0 in this binary field. Mere actor mentions do not establish responsibility.\\
\bottomrule
\end{tabular}
\end{table*}
\aptLtoX{\setcounter{table}{6}}{}
\begin{table*}[htbp]
\ContinuedFloat
\centering
\small
\caption{Structured Codebook (continued)}
\begin{tabular}{@{}>{\raggedright\arraybackslash}p{0.29\textwidth}>{\raggedright\arraybackslash}p{0.686\textwidth}@{}}
\toprule
\textbf{Field or code} & \textbf{Categories and coding criteria} \\
\midrule
\multicolumn{2}{@{}l}{\textbf{Trace interpretations (12 binary codes)}}\\[3pt]
\texttt{INT01} Binary collapse & Claims that binary labels erase differences in the extent of AI involvement.\\
\texttt{INT02} Ownership hook & Interprets the watermark as an ownership mark, rights claim, or DRM.\\
\texttt{INT03} Surveillance/control & Interprets the watermark as infrastructure for tracking, surveillance, censorship, or control.\\
\texttt{INT04} Self-incrimination & Treats the mark as adverse evidence, presumed guilt, or evidence against copyright protection.\\
\texttt{INT05} Quality tax & Attributes reduced quality, style, or code performance specifically to watermarking.\\
\texttt{INT06} Fidelity tampering & Claims damage to verbatim or semantic fidelity, such as quotations or precise technical wording.\\
\texttt{INT07} Vendor self-interest & Attributes watermarking to commercial interests, anti-distillation, data hygiene, or competition.\\
\texttt{INT08} Unreliable signal & Explicitly judges the signal unreliable, removable, prone to false positives, ineffective on short text, or diluted. Neutral mechanism descriptions do not suffice.\\
\texttt{INT09} Limited provenance & Limits the mark to evidence of model involvement, without establishing authorship, ownership, or deception.\\
\texttt{INT10} Retrospective rereading & Reattributes earlier output experiences to previously undisclosed watermark deployment.\\
\texttt{INT11} Contamination/spread & Claims propagation through copying, training cycles, or movement across platforms.\\
\texttt{INT12} Authorship/honesty signal & Treats the watermark as a legitimate indicator of AI writing, cheating, or nondisclosure.\\[5pt]
\multicolumn{2}{@{}l}{\textbf{Legitimacy evaluations (9 binary codes)}}\\[3pt]
\texttt{LEG01} Jurisdiction & Questions decision-making authority, extraterritorial jurisdiction, or global application.\\
\texttt{LEG02} Procedure & Questions notice, consent, opt-out, appeal, closed keys, or independent verification rights.\\
\texttt{LEG03} Ineffective theater & Uses ineffectiveness, evasion, or false positives to challenge the measure's legitimacy.\\
\texttt{LEG04} Disproportionality & Judges coverage disproportionate to low-risk uses.\\
\texttt{LEG05} Distribution & Criticizes unequal costs or misclassification burdens on honest or disadvantaged users.\\
\texttt{LEG06} Corporate power & Questions corporate power, hypocrisy, paid-service obligations, or moral authority.\\
\texttt{LEG07} Transparency support & Explicitly endorses transparency, provenance, or disclosure as a goal.\\
\texttt{LEG08} Trust collapse & Rejects Anthropic's overall credibility beyond disputing a single factual claim.\\
\texttt{LEG09} Privacy & Challenges legitimacy on privacy, tracking, or uninformed data-collection grounds.\\[5pt]
\multicolumn{2}{@{}l}{\textbf{Responses (11 binary codes)}}\\[3pt]
\texttt{ACT01} Accept/normalize & Explicitly accepts, demystifies, or normalizes the current arrangement itself.\\
\texttt{ACT02} Repair proposal & Proposes public verification, visible or graded labeling, or another implementation.\\
\texttt{ACT03} Contest interpretation & Challenges the trace's meaning or the scope of inferences drawn from it.\\
\texttt{ACT04} Delegitimize & Explicitly denies the rule's legitimacy or the authority of its makers or implementers.\\
\texttt{ACT05} Workflow adaptation & Describes anticipatory workflow changes, such as using AI only for suggestions.\\
\texttt{ACT06} Adversarial removal & Reports implementing or explicitly recommends removal or circumvention, including rewriting, model rotation, or OCR. Mentioning a method's existence alone does not qualify.\\
\texttt{ACT07} Exit provider & Declares withdrawal from a provider or movement to another commercial provider, including self-directed conditional intentions.\\
\texttt{ACT08} Exit technology & Declares movement to open, local, or self-hosted models, or cessation of AI use. Recommendations that others exit do not alone qualify as self-directed exit.\\
\texttt{ACT09} Counter-building & Builds or shares removal, detection, scrubbing, or watermarking tools.\\
\texttt{ACT10} Efficacy debate & Takes an explicit position on whether detection or evasion works. Neutral explanations and third-person trend predictions do not suffice.\\
\texttt{ACT11} Collective/legal action & Mobilizes, lobbies, calls for collective boycotts, or advocates or initiates litigation.\\[5pt]
\multicolumn{2}{@{}l}{\textbf{Argumentative resources (12 binary codes)}}\\[3pt]
\texttt{RES01} Technical reasoning & Uses mechanisms, tokens, entropy, thresholds, randomness, or code structure to support a claim.\\
\texttt{RES02} Test/demonstration & Supports a claim with the author's experiments, execution results, code, or demonstrations.\\
\texttt{RES03} External source & Supports a claim with FAQs, papers, news, links, or other external material.\\
\texttt{RES04} Legal/regulatory & Uses law, regulation, contracts, copyright, or litigation in reasoning.\\
\texttt{RES05} Experience/workflow & Uses personal, professional, or workflow experience as evidence.\\
\texttt{RES06} Analogy/metaphor & Advances the argument through an analogy or metaphor.\\
\texttt{RES07} Rights/contract & Invokes property, consumer rights, paid services, or user sovereignty.\\
\texttt{RES08} Moral identity & Uses honesty, cheating, shame, or character judgments in the argument.\\
\texttt{RES09} Market signal & Uses observed or predicted market trends as evidence. A personal exit declaration alone does not qualify.\\
\texttt{RES10} Equity/access & Invokes language, disability, class, access, or unequal enforcement.\\
\texttt{RES11} Affect/humor & Uses emotion, irony, humor, or exaggeration to perform substantive argumentative work.\\
\texttt{RES12} Hypothetical scenario & Constructs a hypothetical comparison or scenario to advance the argument.\\
\bottomrule
\end{tabular}
\end{table*}
\aptLtoX{\setcounter{table}{6}}{}
\begin{table*}[htbp]
\ContinuedFloat
\centering
\small
\caption{Structured Codebook (continued)}
\begin{tabular}{@{}>{\raggedright\arraybackslash}p{0.29\textwidth}>{\raggedright\arraybackslash}p{0.686\textwidth}@{}}
\toprule
\textbf{Field or code} & \textbf{Categories and coding criteria} \\
\midrule
\multicolumn{2}{@{}l}{\textbf{Negotiated distinctions (15 binary codes)}}\\[3pt]
\texttt{ND01} Touched/wrote & Distinguishes AI processing or contact from AI writing.\\
\texttt{ND02} Assistance spectrum & Differentiates proofreading, editing, collaboration, and generation.\\
\texttt{ND03} Provenance/ownership & Distinguishes provenance from authorship or ownership.\\
\texttt{ND04} Goal/implementation & Distinguishes the transparency goal from its current implementation.\\
\texttt{ND05} Text/person tracing & Distinguishes detecting text provenance from tracing a user or account.\\
\texttt{ND06} Efficacy/legitimacy & Distinguishes technical effectiveness from political or ethical legitimacy.\\
\texttt{ND07} Distribution/meaning & Distinguishes distributional preservation from semantic or professional fidelity.\\
\texttt{ND08} Signal/proof & Distinguishes a statistical signal from evidence sufficient for institutional sanctions.\\
\texttt{ND09} Duty/overcompliance & Distinguishes legal duties from voluntary commitments or wider implementation.\\
\texttt{ND10} Removable/lawful & Distinguishes technical removability from legal or normative permission to remove.\\
\texttt{ND12} EU/provider/structure & Differentiates EU compulsion, Anthropic's agency, and structural constraints.\\
\texttt{ND13} Decision/execution & Distinguishes creative decision-making from hands-on execution as grounds for authorship.\\
\texttt{ND14} Provenance/veracity & Distinguishes model origin from the truth of the text's claims or quotations.\\
\texttt{ND15} Verifier/detector & Distinguishes provenance verification with a stated false-positive rate from statistical detection based on distributional inference.\\
\texttt{ND16} Visible/invisible & Explicitly distinguishes visible from invisible marking.\\[5pt]
\multicolumn{2}{@{}l}{\textbf{Process flags (9 binary codes)}}\\[3pt]
\texttt{FLAG\_FACT\_DISPUTE} & Both sides of the focal exchange make opposing claims about the same checkable fact.\\
\texttt{FLAG\_CORRECTIVE\_\allowbreak CHAIN} & The post belongs to at least two rounds of correction or recorrection.\\
\texttt{FLAG\_SELF\_\allowbreak CORRECTION} & The author explicitly revises their own earlier claim.\\
\texttt{FLAG\_POSITION\_\allowbreak SHIFT} & The same author changes policy position or primary attribution within a traceable thread.\\
\texttt{FLAG\_HUMOR} & Humor, irony, or a meme performs a substantive discourse function.\\
\texttt{FLAG\_TOXIC} & Contains hate, personal attacks, stigmatization, or discrimination.\\
\texttt{FLAG\_TOPIC\_DRIFT} & Moves into broader AI art, training data, partisan issues, or personal conflict.\\
\texttt{FLAG\_BACKLASH\_\allowbreak DISCOUNTING} & Dismisses outrage, cancellations, or backlash as performative, temporary, or false.\\
\texttt{FLAG\_GRIEVANCE\_\allowbreak BUNDLE} & Bundles watermarking with at least one other grievance. Linked parent or same-author context may establish the bundle when the focal post explicitly adds watermarking.\\[5pt]
\multicolumn{2}{@{}l}{\textbf{Derived checks, metadata, and aggregation}}\\[3pt]
Four derived checks & \texttt{INT00\_NONE}, \texttt{LEG00\_NONE}, \texttt{ACT00\_NONE}, and \texttt{RES00\_NONE}: set to 1 when every substantive code in the corresponding group is 0 on an \texttt{IN}/\texttt{ADJACENT} post. They are quality-control fields.\\
\addlinespace[3pt]
Two metadata fields & \texttt{CODER}: coder identifier; \texttt{CODER\_NOTES}: evidence, ambiguity, and decision notes.\\
\addlinespace[3pt]
Reply-relation aggregation & Agree: REL01/02/03; disagree: REL04/05/08; reframe: REL06; answer/react: REL07/11; other: REL09/10/\texttt{REL\_NA}.\\
\addlinespace[3pt]
Interactional-move aggregation & Endorse: IM03/04/07/08; oppose: IM05/06/12; reframe: IM09/10; report/ask: IM01/02; action: IM11; meta/humor: IM13/15; other: IM14/16.\\
\addlinespace[3pt]
Scope and boundary rules & \texttt{OUT} posts receive 0 on binary fields, except applicable toxicity/drift flags, and \texttt{NA} on substantive categorical fields; confidence and audit metadata remain. These posts are excluded before analysis. INT requires a claim about the trace itself; LEG requires a legitimacy evaluation; ACT requires a social or practical response; RES requires argumentative use; ND requires an expressed distinction. ND numbering follows the frozen codebook, which contains no ND11.\\
\bottomrule
\end{tabular}
\begin{flushleft}
\textit{Note.} Binary codes are nonexclusive: 1 indicates that the applicable coding criterion is met and 0 that it is not. Each categorical field takes one permitted value, including NA or NONE where specified. The four derived NONE checks are quality-control fields and were not analyzed as independent concepts.
\end{flushleft}
\end{table*}
\setcounter{table}{7}
\begin{table*}[htbp]
\centering
\small
\caption{Pre-Adjudication Reliability for the 13 Categorical and Process Fields}
\label{tab:wm-reliability}
\begin{tabular}{@{}>{\raggedright\arraybackslash}p{0.660\textwidth}rrrr@{}}
\toprule
\textbf{Field} & \textbf{$n$} & \textbf{Agreement} & \textbf{Nominal $\alpha$} & \textbf{Gwet's \textit{AC1}} \\
\midrule
Analytic scope & 150 & .973 & .797 & .971 \\
Primary content focus & 149 & .859 & .831 & .843 \\
Secondary content focus & 149 & .738 & .494 & .720 \\
Current-policy position & 149 & .899 & .833 & .882 \\
Transparency-goal attitude & 149 & .993 & .957 & .993 \\
Primary responsibility & 149 & .872 & .779 & .861 \\
Watermark's role in exit & 149 & .960 & .487 & .959 \\
Exit destination & 149 & .960 & .488 & .959 \\
Relational target type & 149 & 1.000 & 1.000 & 1.000 \\
Fine-grained reply relation & 149 & .792 & .763 & .774 \\
Primary interactional move & 149 & .752 & .722 & .733 \\
Secondary interactional move & 149 & .805 & $-.020$ & .802 \\
Coder confidence & 149 & .879 & .522 & .839 \\
\bottomrule
\end{tabular}
\begin{flushleft}
\textit{Note.} Scope reliability uses all 150 held-out posts; other fields use the 149 posts coded non-OUT by both coders. Nominal alpha was .798 for the derived reply-relation macro-category and .776 for the interactional-move macro-category. \textit{AC1} was at least .80 for the 72 substantive binary codes with reported estimates; the other two had no positive cases for either coder. The four derived NONE checks are excluded from this binary summary. These coefficients assess structured coding, not the interpretive-practice synthesis.
\end{flushleft}
\end{table*}

\subsection{Worked Example and Analytic Comparisons}
\label{app:wm-qualitative}

\subsubsection{A Contribution Account Challenging an Honesty Judgment}
\label{app:wm-worked-example}

We revisited P28's direct reply to the parent post below, drawing on an analytic memo and the final coding records.
Both posts were among the 45 selected posts from a conversation containing 68 relevance-screened, deduplicated posts.
The parent also appeared in P28's context field. Appendix~\ref{app:wm-sampling} describes how the reading files displayed this context.

\begin{quote}
\textbf{Parent of P28:}\\*
Everyone freaking out on here that they will no longer be able to pass AI writing off as their own work due to watermarks is objectively hilarious.
\end{quote}

\begin{quote}
\textbf{P28:}\\*
I'm worried about the reverse. I'm a disabled member of the Society of Authors. AI is assistive technology for me. I dictate: \textgreater{}text file \textgreater{}Scrivener\textgreater{}proof in Claude. It's MY writing. The slop merchants won't care. But I care about being branded with the same watermark.
\end{quote}

The memo, written during the initial reading, noted that P28's account of assistive AI use challenged the view that opposing the watermark signaled concealment.
The excerpts below show how the memo recorded that view and proposed a code for claims that a single mark obscured differences in AI involvement.

\begin{quote}
The watermark harms only those who want to pass AI work off as human writing; opposition itself is taken as evidence of guilt (``guilty conscience'').

The trace flattens degrees of involvement \ldots{} a separate code is recommended rather than inclusion under general ``misattribution.''
\end{quote}

The first-round synthesis brought this concern about degrees of involvement together with related observations across issues.
In the final codebook, INT01 records claims that a binary mark erases such differences.
Table~\ref{tab:wm-worked-example} reproduces selected final codes for this exchange.

\begin{table*}[htbp]
\centering
\small
\caption{Selected Recorded Codes for the P28 Parent--Reply Exchange}
\label{tab:wm-worked-example}
\begin{tabular}{@{}>{\raggedright\arraybackslash}p{0.320\textwidth}>{\raggedright\arraybackslash}p{0.320\textwidth}>{\raggedright\arraybackslash}p{0.320\textwidth}@{}}
\toprule
\textbf{Field} & \textbf{Parent of P28} & \textbf{P28} \\
\midrule
{}Current-policy position & \texttt{P1\_\allowbreak{}ACCEPT} & \texttt{P3\_\allowbreak{}OPPOSE} \\
Transparency-goal attitude & \texttt{SUPPORT} & \texttt{NOT\_\allowbreak{}STATED} \\
Trace interpretations & \texttt{INT12=1} & \texttt{INT01=1; INT04=1} \\
Legitimacy evaluations & \texttt{LEG07=1} & \texttt{LEG05=1} \\
Argumentative resources & \texttt{RES08=1} & \texttt{RES05=1; RES10=1} \\
Response actions & \texttt{ACT01=1} & \texttt{ACT03=1} \\
Negotiated distinctions & \texttt{ND01=0; ND02=0} & \texttt{ND01=1; ND02=1} \\
Relational target & \texttt{none} & \texttt{parent} \\
Reply relation & \texttt{REL\_\allowbreak{}NA} & \texttt{REL05\_\allowbreak{}DISAGREE\_\allowbreak{}NORM} \\
Primary interactional move & \texttt{IM15\_\allowbreak{}META\_\allowbreak{}COMMENT} & \texttt{IM06\_\allowbreak{}CHALLENGE\_\allowbreak{}REBUT} \\
\bottomrule
\end{tabular}
\begin{flushleft}
\textit{Note.} Entries reproduce selected final coding records; definitions appear in Table~\ref{tab:wm-human-codebook}. P28 belonged to the double-coded and adjudicated pilot set; its parent was single-coded with the frozen codebook.

\end{flushleft}
\end{table*}

P28's saved coding note documents the reasoning behind several coding decisions.

\begin{quote}
A disabled writer's assistive technology use is branded with the same watermark \(\rightarrow\) LEG05 + RES10 + INT01. ``\textit{I'm worried about the reverse}'' reverses the parent's cheating frame. Boundary: REL05 versus REL06/REL08.
\end{quote}

The final record uses REL05 for disagreement with a normative judgment.
The note shows that reframing (REL06) and a counterexample (REL08) were also considered.

To interpret the exchange, we examined how P28 responded to the parent's claim.
The parent treats resistance to marking as concern about losing the ability to conceal AI writing.
P28's ``\textit{I'm worried about the reverse}'' challenges this account of opponents' motives.
The writer reports a sequence of dictation, work in Scrivener, and proofreading in Claude, then asserts ``\textit{It's MY writing.}''
The reply openly acknowledges AI involvement while disputing what the shared mark implies about contribution.

Read alongside the authorship arguments in P24--P25 and the disclosure argument in P27 (Table~\ref{tab:wm-interpretive-evidence}), the exchange supports a distinction between reasoning about contribution and judgments about honesty.
We describe the parent's reasoning as Moralizing the Trace and the reply's contribution account as Reconstructing Contribution.
They overlap within this exchange because an account of writing work is used to challenge a moral inference.
The post-level codes identify relevant claims and reply relations. Our interpretation concerns how those claims function together in the exchange.

\emph{Source note.} Memo excerpts come from reading notes dated August 27, 2026 covering multiple posts and exchanges.
Memo and coding-note excerpts are translated from Chinese. Ellipses mark omissions.
Post quotations retain their original wording and capitalization, with HTML character entities decoded for display.

\subsubsection{Comparisons Supporting the Four Interpretive Practices}
\label{app:wm-second-cycle}

Table~\ref{tab:wm-interpretive-evidence} presents the comparisons underlying the four interpretive practices.
We compared arguments about similar issues, arguments supporting the same policy position, and exchanges in which one kind of reasoning challenged another.
The comparisons concern what participants sought to establish through their arguments and the reasons they offered.

\begin{table*}[htbp]
\centering
\small
\caption{Comparisons Supporting the Interpretive Practices}
\label{tab:wm-interpretive-evidence}
\begin{tabular}{@{}>{\raggedright\arraybackslash}p{0.320\textwidth}>{\raggedright\arraybackslash}p{0.320\textwidth}>{\raggedright\arraybackslash}p{0.320\textwidth}@{}}
\toprule
\textbf{Comparison} & \textbf{Analytical distinction} & \textbf{Practice or relationship clarified} \\
\midrule
{}P24 argues that treating copy editing as authorship would also make human copy editors authors. P25 argues that polishing constitutes writing: ``\textit{The ideas may be yours, but the writing is not.}'' & These arguments reach different attribution judgments by evaluating which activities count as writing. Their shared focus is the distribution and significance of human and model work. & Reconstructing Contribution captures this form of reasoning across differing attribution judgments. \\
\addlinespace[3pt]
P25 and P27 both accept the arrangement. P25 emphasizes the model's production of wording in grounding attribution; P27 emphasizes that ``\textit{there shouldn't be anything to hide.}'' & The comparison separates an emphasis on who performed writing work from an emphasis on what acceptance or resistance implies about honesty. & The comparison distinguishes Reconstructing Contribution from Moralizing the Trace. \\
\addlinespace[3pt]
P18 limits detection to evidence of model involvement. P29 asks who can independently verify the mark, and P30 distinguishes a mark's existence from a verification process usable in court. & Limiting what a signal establishes differs from deciding who can verify it and under what conditions it can support consequential judgments. & The comparison distinguishes Bounding the Trace from Adjudicating the Trace. \\
\addlinespace[3pt]
P19 accepts a mark that ``\textit{identifies the tools you used.}'' P20 calls for additional metadata showing human judgment because marking does not distinguish generation from heavy editing. & Both treat detection as limited evidence of model involvement, but they differ over whether that record is sufficient or needs repair. & Bounding the Trace can accompany acceptance or a repair proposal. \\
\addlinespace[3pt]
The parent of P28 mocks opponents as people unable to pass AI writing off as their own. P28 openly describes assistive AI use while rejecting the implication of the shared mark. & A contribution account challenges a judgment about honesty within one reply exchange. & Reconstructing Contribution and Moralizing the Trace can overlap in the same exchange. \\
\bottomrule
\end{tabular}
\begin{flushleft}
\textit{Note.} P labels identify posts used in the Findings. Rows compare selected arguments and exchanges. The selected saved codes for the worked exchange appear in Table~\ref{tab:wm-worked-example}.

\end{flushleft}
\end{table*}

The distinctions matter because an answer about what detection indicates does not answer who should verify the result or act on it.
Likewise, an account of who supplied wording does not settle whether objecting to a classification implies dishonesty.
Retaining these differences made it possible to explain disagreements within a topic or policy position and to trace how one form of reasoning challenged another.
The four practices summarize these recurring forms of argument across the cases.

\subsection{Response Operationalization and Integration}
\label{app:wm-responses}

We mapped the action codes in Table~\ref{tab:wm-response-fields} to four nonexclusive response repertoires.
These mappings provided the basis for post-level counts. Our qualitative analysis examined how participants justified each response.

\begin{table*}[htbp]
\centering
\small
\caption{Response Repertoires and Their Structured Fields}
\label{tab:wm-response-fields}
\begin{tabular}{@{}>{\raggedright\arraybackslash}p{0.11\textwidth}>{\raggedright\arraybackslash}p{0.31\textwidth}>{\raggedright\arraybackslash}p{0.540\textwidth}@{}}
\toprule
\textbf{Response} & \textbf{Structured field} & \textbf{Evidence required} \\
\midrule
Accept & \texttt{ACT01\_\allowbreak{}ACCEPT\_\allowbreak{}NORMALISE} & Explicit acceptance, demystification, or normalization of the current watermarking arrangement. \\
\addlinespace[3pt]
Repair & \texttt{ACT02\_\allowbreak{}REPAIR\_\allowbreak{}PROPOSAL} & A proposal to change the implementation, such as public verification, visible labels, or graded labels. \\
\addlinespace[3pt]
Remove & \texttt{ACT06\_\allowbreak{}ADVERSARIAL\_\allowbreak{}REMOVAL} & Self-reported implementation of a removal or circumvention method, or an explicit recommendation of one. \\
\addlinespace[3pt]
Exit & \texttt{ACT07\_\allowbreak{}EXIT\_\allowbreak{}PROVIDER} or \texttt{ACT08\_\allowbreak{}EXIT\_\allowbreak{}TECHNOLOGY} (or both) & Self-reported withdrawal or an intention to withdraw, including conditional intentions. This includes leaving a commercial provider, moving to open/\allowbreak{}local/\allowbreak{}self-hosted models, or stopping AI use. \\
\bottomrule
\end{tabular}
\begin{flushleft}
\textit{Note.} A post could express more than one response repertoire. A post with either or both exit codes was counted once under Exit. Field definitions appear in Table~\ref{tab:wm-human-codebook}.

\end{flushleft}
\end{table*}

We distinguished a repair proposal from a repair policy position.
The action code ACT02\_\allowbreak{}REPAIR\_\allowbreak{}PROPOSAL records a proposed implementation change.
The policy-position category P2\_\allowbreak{}REPAIR requires both support for the transparency or provenance goal and a demand to change the implementation.
We also recorded explicit goal endorsement with LEG07\_\allowbreak{}SUPPORT\_\allowbreak{}TRANSPARENCY and goal attitude with POS\_\allowbreak{}transparency\_\allowbreak{}goal (SUPPORT, OPPOSE, MIXED, or NOT\_\allowbreak{}STATED).
These fields were coded separately.
POS\_\allowbreak{}transparency\_\allowbreak{}goal was coded directly from the post's own wording and was not derived automatically from ACT02 or LEG07.

Posts coded for building or sharing a tool (ACT09\_\allowbreak{}COUNTER\_\allowbreak{}BUILDING) qualified as Remove only if they were also coded ACT06\_\allowbreak{}ADVERSARIAL\_\allowbreak{}REMOVAL, that is, if the author reported implementing or explicitly recommended a removal or circumvention method.
A neutral report that a method existed was insufficient.

Exit required the author's own reported withdrawal or intention to withdraw, including conditional intentions.
Recommendations that others leave and predictions about others' behavior did not by themselves qualify.
ACT08\_\allowbreak{}EXIT\_\allowbreak{}TECHNOLOGY includes movement to open, local, or self-hosted models as well as stopping AI use.
We recorded the destination and the watermark's stated role in the decision separately.
Role categories were primary, contributory, symbolic/last straw, and unmentioned.
Coders assigned the watermark's role using only the current post's wording.

\subsection{Parent--Reply Position Comparison}
\label{app:wm-network}

To compare coded policy positions within exchanges, we paired each reply with its recorded parent when both posts were in the final analytic corpus and the reply's coded target was \texttt{parent} or \texttt{both}.
After removing duplicate pairs, we obtained 1,007 pairs involving 1,092 posts across 39 conversations.
These pairs came from the 35 selected conversations and four other conversations represented in the supplementary post sample.
We also retained the reply-relation and interactional-move macro-categories for each pair.

\begin{figure*}[htbp]
\centering
\begin{minipage}[t]{0.48\linewidth}
\centering
{\small\textbf{Panel (A).} Observed reply network}\par
\includegraphics[width=\linewidth]{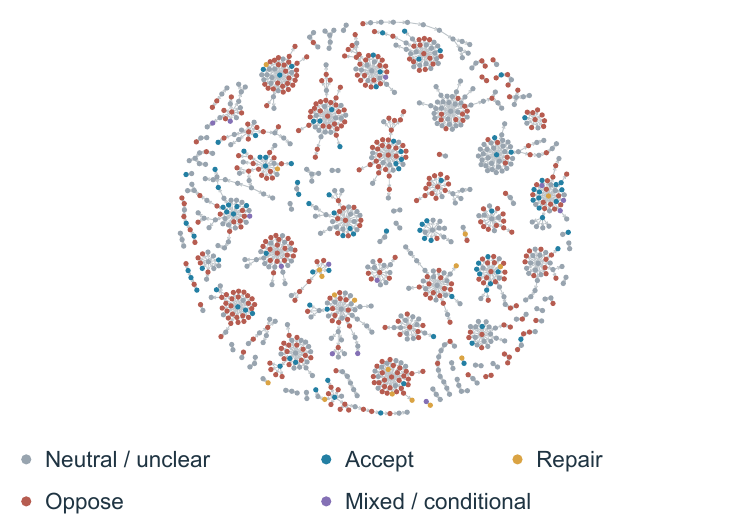}
\end{minipage}\hfill
\begin{minipage}[t]{0.48\linewidth}
\centering
{\small\textbf{Panel (B).} Reply counts by policy position}\par
\includegraphics[width=\linewidth]{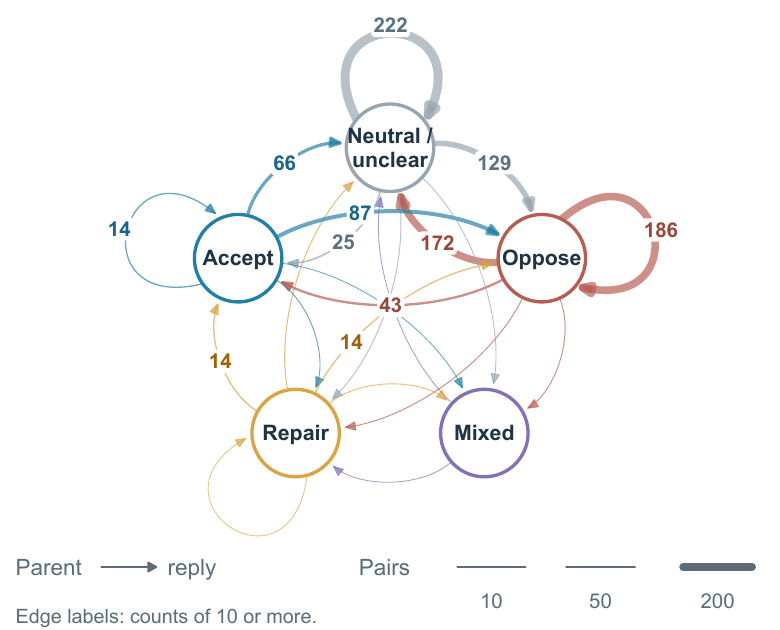}
\end{minipage}\par
\medskip
{\small\textbf{Panel (C).} Reply percentages by parent position}\par
\includegraphics[width=0.98\linewidth]{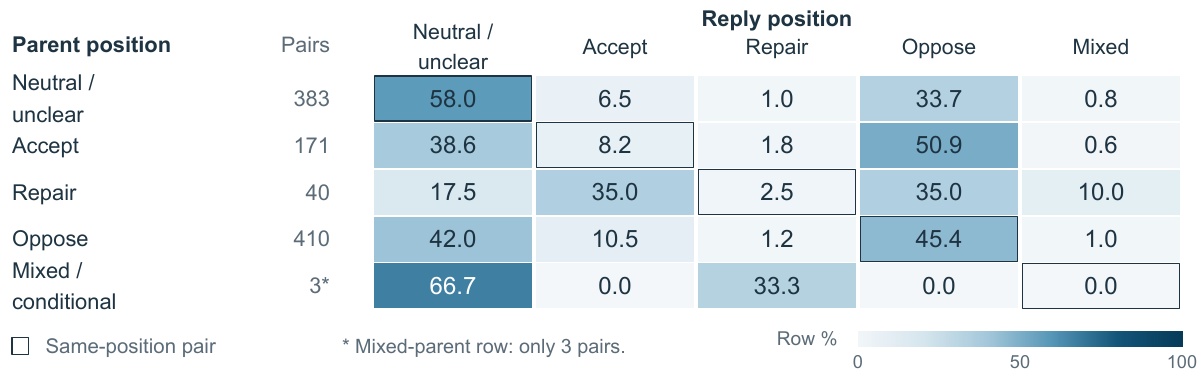}
\caption{Reply relationships among 1,092 posts (1,007 parent--reply pairs). Panel (A). Post-level reply network, colored by policy position. Panel (B). Position-level network, with edge width indicating pair counts. Panel (C). Reply-position percentages within each parent position; Pairs gives row totals. Arrows run from parent to reply.}
\label{fig:wm-reply-positions}
\Description{Three panels describe the same 1,007 parent-to-reply relations. Panel A shows 1,092 post nodes in 85 disconnected components from 39 conversations, with posts colored by policy position. Panel B aggregates these relations into a directed network of five position categories. Edge width encodes pair counts, arrow color identifies the parent position, and loops represent matching positions. The accepting-to-opposing arrow represents 87 pairs; the reverse arrow represents 43. Panel C gives row percentages: 50.9 percent of replies to accepting parents oppose, whereas 10.5 percent of replies to opposing parents accept.}
\end{figure*}

All three panels of Figure~\ref{fig:wm-reply-positions} use these pairs.
Panel A shows posts as nodes and parent--reply links as arrows.
Nodes have equal size and are colored by policy position.
Node positions were calculated with the Fruchterman--Reingold layout in R's igraph package (seed 20260908).
The layout used an undirected version of the graph without policy-position labels. The plotted arrows retain the parent-to-reply direction.
The 85 weakly connected components represent disconnected conversation fragments. Their relative placement has no substantive interpretation.

Panel B groups the pairs by parent and reply position, showing directed links between the five policy-position categories.
Arrows run from the parent's position to the reply's position. Self-loops represent pairs with the same position at both ends.
All 22 links with nonzero counts are shown, with count labels for links containing at least 10 pairs.
Line width increases linearly with pair count, with a minimum width to keep rare links visible.
Category nodes have equal size and fixed positions for presentation.
Panel C shows the distribution of reply positions within each parent-position category as row percentages.

We report counts, row percentages, the proportions of pairs sharing a position label, and Cramér's \(V\) as a descriptive measure of association (Appendix~\ref{app:wm-reply-evidence}).
Posts can appear in multiple pairs, and authors can contribute multiple posts.
These summaries describe observed reply links within the purposive sample. They do not estimate influence or changes in an individual's position.

\section{Supplementary Evidence for the Watermark Findings}
\label{app:wm-findings-evidence}

Table~\ref{tab:cluster-map} shows the distribution of the 21,313 posts retained by relevance screening across topic clusters.
Tables~\ref{tab:focus-position}--\ref{tab:response-repertoires} and~\ref{tab:wm-supporting-codes} summarize the structured coding of the 1,537-post analytic corpus. Table~\ref{tab:reply-transitions} reports the policy-position comparison for 1,007 parent--reply pairs.
A post may carry several binary codes and express more than one response.
Table~\ref{tab:wm-practice-response} in the main text uses selected examples to show how the four interpretive practices connect to different responses.

\subsection{Discussion Topics Identified by Clustering}
\label{app:wm-cluster-evidence}

By post count, the three largest issue domains were \textit{Authorship, editing, and co-creation} (T05), \textit{Robustness, evasion, and removal} (T03), and \textit{Mechanism, detection, and output quality} (T02).
Together, they contained 12,812 posts (60.1\%).
Table~\ref{tab:cluster-map} lists all 21 clusters with their issue domains and their post counts.
Table~\ref{tab:wm-topic-examples-v2} summarizes the nine issue domains.
Appendix~\ref{app:wm-clustering} describes the clustering procedure and diagnostics.

\begin{table*}[htbp]
\centering
\small
\caption{Topic Clusters Among the 21,313 Posts Retained by Relevance Screening}
\label{tab:cluster-map}
\begin{tabular}{@{}ll>{\raggedright\arraybackslash}p{0.737\textwidth}rr@{}}
\toprule
\textbf{Domain} & \textbf{Cluster} & \textbf{Cluster description} & \textbf{Posts} & \textbf{\%} \\
\midrule
T01 & S01.1 & Quoted announcement news and immediate reactions & 698 & 3.3 \\
T01 & S01.2 & News reports and policy summaries & 504 & 2.4 \\
T01 & S01.3 & Product rollout and explanations of invisible watermarks & 573 & 2.7 \\
T01 & S01.4 & Brief announcements about watermark detection & 519 & 2.4 \\
\addlinespace[2pt]
T02 & S02.1 & Critiques of watermark robustness and security & 1,416 & 6.6 \\
T02 & S02.2 & Token-distribution mechanisms and output quality & 769 & 3.6 \\
T02 & S02.3 & Technical explanations and link promotion & 1,199 & 5.6 \\
\addlinespace[2pt]
T03 & S03.1 & Open-source removal tools and widely shared repositories & 663 & 3.1 \\
T03 & S03.2 & Context-dependent replies about evasion and watermark mechanisms & 3,915 & 18.4 \\
\addlinespace[2pt]
T04 & S04.1 & Critiques of EU regulation and global governance & 1,128 & 5.3 \\
T04 & S04.2 & Regulation beyond EU borders, ownership, and provider control & 1,370 & 6.4 \\
\addlinespace[2pt]
T05 & S05.1 & Disclosure norms for AI-assisted editing & 376 & 1.8 \\
T05 & S05.2 & Arguments that proofreading does not make AI the author & 920 & 4.3 \\
T05 & S05.3 & Agreement and brief reactions in authorship discussions & 470 & 2.2 \\
T05 & S05.4 & Authenticity and legitimate AI assistance & 3,084 & 14.5 \\
\addlinespace[2pt]
T06 & S06.1 & Discussion of subscription cancellations and criticism of the provider & 370 & 1.7 \\
T06 & S06.2 & Model switching and other discussions of Claude use & 664 & 3.1 \\
\addlinespace[2pt]
T07 & S07.1 & Jokes about detection and copy-paste reactions & 513 & 2.4 \\
T07 & S07.2 & Short questions, jokes, and confusion & 1,016 & 4.8 \\
\addlinespace[2pt]
T08 & S08.1 & Discussion of effects on creators and industry & 654 & 3.1 \\
\addlinespace[2pt]
T09 & S09.1 & General AI news summaries & 492 & 2.3 \\
\midrule
\multicolumn{3}{@{}l}{Total} & 21,313 & 100.0 \\
\bottomrule
\end{tabular}
\begin{flushleft}
\textit{Note.} Each post contributes to one cluster. Percentages are based on 21,313 posts and rounded independently to one decimal place. Descriptions summarize each cluster's distinctive terms and representative posts (Appendix~\ref{app:wm-clustering}). Issue-domain codes match Table~\ref{tab:wm-topic-examples-v2}.

\end{flushleft}
\end{table*}

\subsection{Structured Content Focus and Policy Position}
\label{app:wm-focus-evidence}

Using the manually assigned codes, we compared policy positions across primary content-focus categories in the 1,537-post analytic corpus (Table~\ref{tab:focus-position}).
The position totals were 687 neutral/unclear, 151 accepting, 37 repair-oriented, 638 opposing, and 24 mixed/conditional posts.
Among the 850 posts outside the neutral/unclear category, 638 opposed the arrangement (75.1\%).
Cramér's \(V\) = .263 describes the association between primary content focus and policy position within this corpus.

\begin{table*}[htbp]
\centering
\small
\caption{Primary Content Focus by Policy Position in the 1,537-Post Analytic Corpus}
\label{tab:focus-position}
\begin{tabular}{@{}>{\raggedright\arraybackslash}p{0.515\textwidth}rrrrrr@{}}
\toprule
\textbf{Content focus} & \textbf{$n$} & \textbf{\shortstack[r]{Neutral/\\unclear}} & \textbf{Accept} & \textbf{Repair} & \textbf{Oppose} & \textbf{\shortstack[r]{Mixed/\\conditional}} \\
\midrule
Trace meaning & 97 & 57 (58.8\%) & 16 (16.5\%) & 5 (5.2\%) & 19 (19.6\%) & 0 (0.0\%) \\
Mechanism and quality & 446 & 287 (64.3\%) & 28 (6.3\%) & 5 (1.1\%) & 122 (27.4\%) & 4 (0.9\%) \\
Authorship and ownership & 214 & 63 (29.4\%) & 32 (15.0\%) & 9 (4.2\%) & 106 (49.5\%) & 4 (1.9\%) \\
Governance and authority & 175 & 38 (21.7\%) & 9 (5.1\%) & 13 (7.4\%) & 109 (62.3\%) & 6 (3.4\%) \\
Harm and distribution & 94 & 11 (11.7\%) & 10 (10.6\%) & 4 (4.3\%) & 66 (70.2\%) & 3 (3.2\%) \\
Responsibility and blame & 68 & 22 (32.4\%) & 1 (1.5\%) & 1 (1.5\%) & 43 (63.2\%) & 1 (1.5\%) \\
Response and market & 219 & 60 (27.4\%) & 10 (4.6\%) & 0 (0.0\%) & 148 (67.6\%) & 1 (0.5\%) \\
Meta-debate & 189 & 117 (61.9\%) & 43 (22.8\%) & 0 (0.0\%) & 24 (12.7\%) & 5 (2.6\%) \\
Reporting and other & 35 & 32 (91.4\%) & 2 (5.7\%) & 0 (0.0\%) & 1 (2.9\%) & 0 (0.0\%) \\
\bottomrule
\end{tabular}
\begin{flushleft}
\textit{Note.} Policy-position cells show counts and row percentages. \(n\) is the row total. Each post received one primary content-focus code and one policy-position code, assigned separately.
\end{flushleft}
\end{table*}

\subsection{Attribution-Related Codes}
\label{app:wm-attribution-evidence}

Table~\ref{tab:calibration-position} reports the distribution of policy positions among posts carrying each of nine attribution-related codes.
A post can receive several codes and therefore appear in more than one row.
These counts describe structured post-level codes and do not measure the four interpretive practices, which we developed through qualitative comparison (Appendix~\ref{app:wm-qualitative}).

Of the 83 posts carrying INT12, 70 were coded as accepting the arrangement (84.3\%).
INT12 captures claims that the watermark is a legitimate indicator of AI writing, cheating, or nondisclosure.
Because this code includes approval of the mark's role, it overlaps conceptually with acceptance of the arrangement.
The percentage therefore describes how often these evaluations co-occurred among posts carrying INT12 and should not be read as an independent association.

\begin{table*}[htbp]
\centering
\small
\caption{Policy Positions of Posts Carrying Attribution-Related Codes}
\label{tab:calibration-position}
\begin{tabular}{@{}>{\raggedright\arraybackslash}p{0.522\textwidth}rrrrrr@{}}
\toprule
\textbf{Structured code} & \textbf{$n$} & \textbf{\shortstack[r]{Neutral/\\unclear}} & \textbf{Accept} & \textbf{Repair} & \textbf{Oppose} & \textbf{\shortstack[r]{Mixed/\\conditional}} \\
\midrule
\texttt{INT01} Binary collapse & 89 & 10 (11.2\%) & 0 (0.0\%) & 11 (12.4\%) & 65 (73.0\%) & 3 (3.4\%) \\
\texttt{INT04} Self-incrimination & 72 & 8 (11.1\%) & 7 (9.7\%) & 4 (5.6\%) & 52 (72.2\%) & 1 (1.4\%) \\
\texttt{INT09} Limited provenance & 100 & 41 (41.0\%) & 15 (15.0\%) & 14 (14.0\%) & 28 (28.0\%) & 2 (2.0\%) \\
\texttt{INT12} Authorship/honesty signal & 83 & 6 (7.2\%) & 70 (84.3\%) & 1 (1.2\%) & 1 (1.2\%) & 5 (6.0\%) \\
\texttt{ND01} Touched/wrote & 61 & 12 (19.7\%) & 3 (4.9\%) & 9 (14.8\%) & 36 (59.0\%) & 1 (1.6\%) \\
\texttt{ND02} Assistance spectrum & 95 & 17 (17.9\%) & 8 (8.4\%) & 11 (11.6\%) & 53 (55.8\%) & 6 (6.3\%) \\
\texttt{ND03} Provenance/ownership & 46 & 18 (39.1\%) & 4 (8.7\%) & 6 (13.0\%) & 18 (39.1\%) & 0 (0.0\%) \\
\texttt{ND08} Signal/proof & 28 & 6 (21.4\%) & 1 (3.6\%) & 4 (14.3\%) & 16 (57.1\%) & 1 (3.6\%) \\
\texttt{ND13} Decision/execution & 36 & 16 (44.4\%) & 2 (5.6\%) & 1 (2.8\%) & 17 (47.2\%) & 0 (0.0\%) \\
\bottomrule
\end{tabular}
\begin{flushleft}
\textit{Note.} \(n\) is the number of posts carrying each code. Cells show counts and percentages within that group. Code definitions appear in Table~\ref{tab:wm-human-codebook}.
\end{flushleft}
\end{table*}

\subsection{Response Repertoires and Policy Positions}
\label{app:wm-response-evidence}

Table~\ref{tab:response-repertoires} shows how policy positions were distributed within each response repertoire in the 1,537-post analytic corpus.
Repair proposals appeared in 43 posts, and 37 posts had a repair policy position.
One post in both groups predated the search window and proposed using provenance records to compensate creators.
Of these 37 posts, 29 also proposed a repair. In the same group, 29 distinguished the goal from its implementation (ND04).

Explicit endorsement of transparency, recorded as LEG07\_\allowbreak{}SUPPORT\_\allowbreak{}TRANSPARENCY\({}=1\), appeared in 32 of the 37 repair-position posts and 27 of the 43 repair-response posts.
This code is distinct from the SUPPORT value of the separately coded POS\_\allowbreak{}transparency\_\allowbreak{}goal field.
Appendix~\ref{app:wm-responses} explains these fields and the response mappings.

Of the 35 Exit posts, 13 named another commercial provider as the destination, five named open or local models, and two referred to stopping AI use.
The remaining 15 did not specify a destination.
These records covered self-reported departures and intentions, including conditional intentions.

\begin{table*}[htbp]
\centering
\small
\caption{Response Repertoires by Policy Position}
\label{tab:response-repertoires}
\begin{tabular}{@{}lrrrrrrr>{\raggedright\arraybackslash}p{0.362\textwidth}@{}}
\toprule
\textbf{Response} & \textbf{$n$} & \textbf{\shortstack[r]{Corpus\\\%}} & \textbf{\shortstack[r]{Neutral/\\unclear}} & \textbf{Accept} & \textbf{Repair} & \textbf{Oppose} & \textbf{\shortstack[r]{Mixed/\\conditional}} & \textbf{Modal focus} \\
\midrule
Accept/normalize & 128 & 8.3 & 6 & 115 & 1 & 0 & 6 & Meta-debate (36) \\
Repair & 43 & 2.8 & 3 & 0 & 29 & 5 & 6 & Governance and authority (17) \\
Remove & 78 & 5.1 & 10 & 1 & 1 & 66 & 0 & Response and market (65) \\
Exit & 35 & 2.3 & 4 & 0 & 0 & 31 & 0 & Response and market (29) \\
\bottomrule
\end{tabular}
\begin{flushleft}
\textit{Note.} A post can contribute to more than one response repertoire. Corpus percentages use 1,537 posts, and the five policy-position columns show counts. Exit combines ACT07 and ACT08. The one post carrying both codes is counted once. The final column gives the most common primary content focus, with its post count in parentheses.
\end{flushleft}
\end{table*}

\subsection{Policy Positions in Observed Replies}
\label{app:wm-reply-evidence}

Using the same post-level policy-position codes, we cross-tabulated the positions of parent posts and their replies (Table~\ref{tab:reply-transitions}).
Both posts shared a position label in 423 of the 1,007 pairs (42.0\%).
Of the 377 pairs in which neither post was coded as neutral/unclear, 201 had matching position labels (53.3\%).
Cramér's \(V\) = .170 summarizes the association in the full 1,007-pair table.
The mixed/conditional parent row contains only three pairs, so its row percentages should be read with caution.

\begin{table*}[htbp]
\centering
\small
\caption{Policy Positions in Observed Parent--Reply Pairs}
\label{tab:reply-transitions}
\begin{tabular}{@{}>{\raggedright\arraybackslash}p{0.476\textwidth}rrrrrr@{}}
\toprule
\textbf{Parent position} & \textbf{Pairs} & \textbf{\shortstack[r]{Neutral/\\unclear reply}} & \textbf{\shortstack[r]{Accept\\reply}} & \textbf{\shortstack[r]{Repair\\reply}} & \textbf{\shortstack[r]{Oppose\\reply}} & \textbf{\shortstack[r]{Mixed/\\conditional\\reply}} \\
\midrule
Neutral/unclear & 383 & 222 (58.0\%) & 25 (6.5\%) & 4 (1.0\%) & 129 (33.7\%) & 3 (0.8\%) \\
Accept & 171 & 66 (38.6\%) & 14 (8.2\%) & 3 (1.8\%) & 87 (50.9\%) & 1 (0.6\%) \\
Repair & 40 & 7 (17.5\%) & 14 (35.0\%) & 1 (2.5\%) & 14 (35.0\%) & 4 (10.0\%) \\
Oppose & 410 & 172 (42.0\%) & 43 (10.5\%) & 5 (1.2\%) & 186 (45.4\%) & 4 (1.0\%) \\
Mixed/conditional & 3 & 2 (66.7\%) & 0 (0.0\%) & 1 (33.3\%) & 0 (0.0\%) & 0 (0.0\%) \\
\bottomrule
\end{tabular}
\begin{flushleft}
\textit{Note.} Cells show counts and percentages within each parent-position row. The Pairs column gives the row total. Position labels refer to posts, and a post can appear in more than one pair.
\end{flushleft}
\end{table*}

\subsection{Selected Codes Used in the Findings}
\label{app:wm-additional-evidence}

Table~\ref{tab:wm-supporting-codes} reports post-level counts for selected codes relevant to the Findings and Discussion, covering responses, argumentative resources, interaction patterns, and legitimacy judgments.

\begin{table*}[htbp]
\centering
\small
\caption{Counts for Selected Codes Used in the Findings}
\label{tab:wm-supporting-codes}
\begin{tabular}{@{}>{\raggedright\arraybackslash}p{0.25\textwidth}>{\raggedright\arraybackslash}p{0.643\textwidth}rr@{}}
\toprule
\textbf{Code} & \textbf{What the code records} & \textbf{$n$} & \textbf{\%} \\
\midrule
\texttt{ACT10} & Explicit views on whether detection or evasion works & 129 & 8.4 \\
\texttt{RES01} & Technical reasoning used to support a claim & 349 & 22.7 \\
\texttt{RES03} & External sources used as evidence & 104 & 6.8 \\
\texttt{RES02} & The author's reported tests or demonstrations used as evidence & 23 & 1.5 \\
\texttt{RES05} & Personal, professional, or workflow experience used to support a claim & 113 & 7.4 \\
\texttt{FLAG\_\allowbreak{}FACT\_\allowbreak{}DISPUTE} & Opposing claims about the same fact within an exchange & 159 & 10.3 \\
\texttt{FLAG\_\allowbreak{}SELF\_\allowbreak{}CORRECTION} & Explicit self-correction & 5 & 0.3 \\
\texttt{FLAG\_\allowbreak{}POSITION\_\allowbreak{}SHIFT} & An explicit change in policy position or primary responsibility attribution by the same author within a traceable thread & 1 & 0.1 \\
\texttt{LEG06} & Challenges to corporate power or moral authority & 164 & 10.7 \\
\texttt{LEG05} & Concerns about unequal costs or misclassification burdens & 88 & 5.7 \\
\texttt{LEG04} & Concerns that watermarking is disproportionate for low-risk uses & 83 & 5.4 \\
\texttt{LEG08} & Rejection of Anthropic's overall credibility & 82 & 5.3 \\
\texttt{LEG02} & Concerns about notice, consent, opt-out, appeals, or verification access & 58 & 3.8 \\
\texttt{LEG01} & Questions about who may set the rules and where they apply & 47 & 3.1 \\
\bottomrule
\end{tabular}
\begin{flushleft}
\textit{Note.} \(n\) counts posts with the code recorded as 1. Percentages use all 1,537 posts in the analytic corpus as the denominator. A post can contribute to more than one row. Full definitions appear in Table~\ref{tab:wm-human-codebook}.

\end{flushleft}
\end{table*}

\end{document}